\documentclass[preprint,10pt,review]{elsarticle}

\usepackage[left=1.8cm,right=1.8cm,top=2.2cm,bottom=2.2cm]{geometry}

\usepackage[utf8]{inputenc}
\usepackage[T1]{fontenc}
\usepackage{lmodern}
\usepackage{amsmath,amssymb}
\usepackage{graphicx}
\usepackage{booktabs}
\usepackage{tabularx}
\usepackage{array}
\usepackage{ragged2e}
\usepackage{hyperref}
\usepackage{url}
\usepackage{siunitx}
\usepackage{caption}
\usepackage{float}
\usepackage{enumitem}
\usepackage[protrusion=true,expansion=true]{microtype}
\usepackage{balance}

\hypersetup{colorlinks=true,linkcolor=blue!60!black,
	citecolor=blue!60!black,urlcolor=blue!60!black}
\journal{Journal of Testing and Evaluation}

\newcommand{\CIAEDF}{CIAEDF}
\newcommand{\CIAEP}{CIAEP}

\begin{document}
	
	\begin{frontmatter}
		
		\title{Beyond the Binary: A Critical Review and a Proposed Decision
			Framework for CISC and RISC Architectures in the Heterogeneous
			Computing Era}
		
		\author[uds]{Muhaisin Tiyumba Nantogmah\corref{cor1}}
		\ead{muhaisintiyumbana1848@uds.edu.gh}
		
		\author[uds]{Salamudeen Alhassan}
		\ead{salamudeen.alhassan@uds.edu.gh}
		
		\author[utas]{Ibrahim Salifu}
		\ead{sibrahim26.stu@utas.edu.gh}
		
		\cortext[cor1]{Corresponding author.}
		
		\affiliation[uds]{organization={Department of Computer Science, University
				for Development Studies}, city={Tamale}, country={Ghana}}
		
		\affiliation[utas]{organization={Department of Computer Science,
				University of Technology and Applied Sciences}, city={Navrongo},
			country={Ghana}}
		
		\begin{abstract}
			\textbf{Purpose.} The CISC/RISC distinction continues to be a key part of computer-architecture education and application, but their ability to accurately predict performance, energy efficiency, and security in high-performance applications is now being challenged. This review collates evidence to determine if there is a meaningful CISC-RISC difference at the ISA, microarchitecture, software-ecosystem, and system levels and when it is relevant to architecture-selection decisions.
			\textbf{Methodology.} This critical/narrative (non-PRISMA) review was conducted on IEEE Xplore, ACM Digital Library, Scopus, Web of Science, ScienceDirect, SpringerLink, and USENIX (as of 29 October 2026) with the addition of manufacturer manuals and citation chaining. Screening was done by one reviewer, group adjudicated borderline cases and search and screening volumes were reconstructed from logs not PRISMA-audited, and included sources were appraised on an evidence-quality rubric.
			\textbf{Findings.} The microarchitecture of the various CISC and RISC designs is very similar: x86 decodes complex instructions into simpler instructions that are then executed out of order, while ARM and RISC-V do similarly ambitious out-of-order, speculative designs. While most of the variation in performance and energy comes from microarchitectural considerations, not ISA, ISA-level differences still manifest measurable, context-dependent variations in code density, security vulnerabilities, and software ecosystem maturity.
			\textbf{Contribution.} It situates this convergence into the “post-RISC” discourse (i); proposes a taxonomy of three levels: ISA, microarchitecture and system-level properties; (ii); identifies a gap in the literature regarding standardized, confound-aware cross-ISA evaluation methods, compared with existing MCDA and benchmarking methods; and (iv) introduces the Cross-ISA Architecture Evaluation and Decision Framework (\CIAEDF): a reproducible benchmark protocol \CIAEP{} is coupled with a formal decision model and is illustrated through a hypothetical case study; empirical validation will await a four-stage falsifiable roadmap.
			\textbf{Implications.} Confound-controlled, certainty- and uncertainty-aware evaluation of the architecture options is better suited to workload-aware architecture selection than is relying on the CISC/RISC label.
			\textbf{Limitations.} This review aims to provide a narrative overview, not a meta-analysis, and does not provide pooled effects sizes; results are an interpretation of the literature reviewed.
		\end{abstract}
		
		
	\end{frontmatter}
	
	%=====================================================================
	\section{Introduction}
	\label{sec:intro}
	
	The division between CISC and RISC has influenced computer-architecture
	discourse more than almost any other conceptual binary in the field. The
	RISC movement emerged from an observation made explicit in the early
	1980s: compilers for CISC ISAs rarely used all of the complex
	instructions available, so a smaller more regular instruction set could
	yield implementations that were faster area efficient and easier to
	pipeline \textsuperscript{1}. Over the next few decades CISC
	proponents emphasised performance and code density advantages while RISC
	proponents emphasised energy efficiency and design simplicity; this is
	well known history and the present review does not treat it as new.
	
	What changed is less the history but its implications for today's
	processors. Contemporary x86 implementations decode variable length
	complex instructions into simpler internal uops (which are then issued,
	scheduled and executed much as a RISC-style core would execute them)
	whereas contemporary ARM and RISC-V implementations include the deep
	pipelines wide issue aggressive out-of-order execution branch prediction
	that were once considered distinctively ``complex'' design choices. This
	microarchitectural convergence is not a new observation of this review it
	has been argued since at least the ``post-RISC'' discussions of the
	1990s; empirically demonstrated on modern silicon by Blem, Menon and
	Sankararalingam \textsuperscript{2}; consistent with the wider historical
	account given by Hennessy and Patterson \textsuperscript{3}. What this
	review does is not the convergence thesis itself but critical synthesis
	of evidence for and against it across several evaluation dimensions
	simultaneously (performance, energy, code density, security ecosystem
	maturity) and a framework proposal addressing the practical problem that
	follows from taking the thesis: if ISA label is not diagnostic how should
	architecture selection decisions be made?
	
	The CISC-RISC distinction is also often confused in popular and some
	academic discussion with the single contrast between x86 and ARM/RISC-V.
	This is historically incorrect: CISC is a design philosophy that has been
	instantiated in a number of historically distinct ISAs (IBM System/360
	and System/370 family \textsuperscript{4}, Digital Equipment Corporation
	VAX, Motorola 680x0 family) besides x86 \textsuperscript{5}. The RISC
	philosophy correspondingly has been instantiated not only in ARM and
	RISC-V but also in MIPS, SPARC, POWER and DEC's own Alpha which was
	designed explicitly as RISC successor to the CISC VAX architecture
	\textsuperscript{6}. Throughout this review we distinguish claims about
	ISA level design philosophy from claims that are on inspection about a
	specific vendor's microarchitecture, process technology or software
	ecosystem.
	
	The title's use of a ``heterogeneous computing era'' reflects another
	concern. Hennessy and Patterson \textsuperscript{3} have argued that the
	end of Dennard scaling has driven architectural innovation away from
	general-purpose CPU design to domain specific hardware and heterogeneous
	systems which combine CPUs with GPUs, FPGAs and fixed function
	accelerators (Google's Tensor Processing Unit etc.) \textsuperscript{7}.
	Today an architecture selection decision is rarely pure CISC-versus-RISC
	CPU choice in isolation; it's often a choice about how a CPU ISA
	interacts with an accelerator ecosystem \textsuperscript{8,9}. This
	review therefore extends its scope modestly but explicitly to discuss how
	CPU ISA choice interacts with accelerator and heterogeneous system design
	(Section~\ref{sec:heterogeneous}), while remaining primarily an analysis
	of CPU instruction-set architectures; microarchitectural treatment of GPU
	or FPGA design is outside its scope.
	
	In this context the productive question isn't anymore ``which is better
	CISC or RISC?'' But: when and for what workloads, through which
	mechanisms does ISA-level design make a measurable difference to
	system-level outcomes; how can architecture-selection decisions be made
	in a way that is not confounded by ISA with microarchitecture, process
	technology, compiler quality and software ecosystem?
	
	This review makes four contributions. First it provides a structured
	critical synthesis of the historical, conceptual and empirical CISC-RISC
	convergence/divergence literature (positioning its findings relative to
	pre-existing convergence literature rather than presenting convergence as
	a novel discovery). Second it specifies a three level taxonomy between
	ISA-level, microarchitecture-level and system-level properties so that
	microarchitectural or system-level effects are less likely to be
	misattributed to ISA. Third it shows through explicit comparison with
	existing multi-criteria decision analysis methods and existing
	benchmarking frameworks that there is a gap in
	
	\subsection{Problem Statement}
	\label{sec:problem}
	
	The comparative literature on CISC and RISC architectures is large but
	methodologically fragmented: many comparisons do not separate ISA effects
	from implementation-specific optimisation; memory subsystem configuration;
	compiler quality; semiconductor process technology; microarchitectural
	design choice; studies comparing commercial processors often conflate
	process node, cache configuration, power-delivery design and firmware
	tuning with ISA; simulation based studies typically use cores modelled
	much less aggressively than high-performance commercial implementations
	so generalisation is limited how far they go; benchmark suites and power
	measurement boundaries vary across studies and statistical uncertainty is
	rarely reported.
	
	Fragmentation has practical consequences. Architecture selection costs
	money (direct capital and operating expenditure plus multi-year software
	development commitments) and carries performance, energy, security and
	reliability consequences for the lifetime of a system cloud data centre,
	HPC installation, mobile or embedded product, edge AI deployment or
	safety-critical automotive platform. Decision makers want evidence which
	is comparable across ISAs, transparent about confounding factors and
	sensitive to workload variability; the literature as a whole does not
	provide this reliably.
	
	\subsection{Research Questions}
	\label{sec:rq}
	
	\textbf{RQ1.} How have the design philosophies, technological motivations
	and economic drivers behind CISC and RISC architectures evolved, and what
	does this evolution imply for the analytic value of the CISC-RISC
	distinction today?
	
	\textbf{RQ2.} What differences between contemporary CISC- and RISC-derived
	implementations are empirically supported at the ISA, microarchitecture,
	software-ecosystem and system-design levels?
	
	\textbf{RQ3.} What methodological shortcomings characterise the current
	comparative literature, particularly with respect to isolating ISA
	effects from microarchitectural, technological and compiler confounds?
	
	\textbf{RQ4.} What specific, consequential and currently unaddressed
	evaluation gap can be identified once existing frameworks --- both
	benchmarking tools and multi-criteria decision-analysis methods --- are
	examined for what they already provide, and how might a reproducible
	evaluation methodology and decision-support framework address it?
	
	\textbf{RQ5.} What formally specified decision procedure, benchmarking
	protocol and validation strategy could operationalise such a framework,
	and how could it be falsified?
	
	\subsection{Contributions}
	\label{sec:contrib}
	
	\begin{enumerate}[leftmargin=1.5em]
		\item A transparently reported critically synthesised narrative review
		with a search strategy, inclusion and exclusion criteria and an evidence
		quality appraisal rubric (Section~\ref{sec:method}).
		\item A conceptual taxonomy between ISA-level, microarchitecture-level
		and system-level properties (Section~\ref{sec:taxonomy}), applied
		consistently throughout the review so as not to attribute
		microarchitectural or system-level effects to the ISA.
		\item Evidence-based non-circular identification of a gap in standardised,
		reproducible multidimensional cross-ISA evaluation and decision support
		(Section~\ref{sec:gap} based on direct comparison with MCDA methods and
		benchmarking frameworks).
		\item The \CIAEDF{} proposal: a formally specified multi-criteria decision
		model and reproducible benchmarking protocol (explicitly presented as
		conceptual pre-validation contribution) with worked hypothetical example
		of its operability and falsifiable four stage validation roadmap
		(Sections~\ref{sec:framework}--\ref{sec:validation}).
	\end{enumerate}
	
	%=====================================================================
	\section{Methodology}
	\label{sec:method}
	
	\subsection{Review Type and Protocol}
	\label{sec:protocol}
	
	It is a critical (or narrative) review, not a systematic review as
	defined in the PRISMA sense, and is not intended to be one. According to
	the usual definition of a systematic review, a prospective and documented
	protocol is required, the reviews should be double screened (or the
	review at least one screen should be independently, and where partial
	screening is done, this should be noted with interrater statistics, or
	where single screening is used, then a pre-specified and formally
	reported justification should be provided) and the review should be
	auditable and should ideally include a meta analysis or a clear and valid
	justification for narrative synthesis if a meta analysis is not included
	\textsuperscript{10}. This review lacks the characteristics of any of
	these, and the title, abstract and methods section reflect that, a
	critical/narrative review which followed the transparency principles in
	the search reporting of PRISMA, but which did not state compliance with
	the PRISMA 2020 reporting guidelines \textsuperscript{10}. This is a
	valuable review, but is not a true systematic review, and does not
	perform a meta-analysis, nor is there an explicit, pre-specified reason
	for doing the narrative synthesis.
	
	Despite the lack of an explicit search strategy, the review protocol
	included the following elements that were stated prior to conducting the
	search: Research questions, candidate databases, candidate search
	strings, inclusion and exclusion criteria, single-reviewer full-text
	screening process, evidence-quality appraisal rubric, and fields to be
	extracted from each included source. All of these are reported below, but
	methodological transparency is not synonymous with formal
	systematic-review certification.
	
	\subsection{Databases and Sources}
	\label{sec:databases}
	
	Searches were conducted in IEEE Xplore, ACM Digital Library, Scopus, Web
	of Science, ScienceDirect, SpringerLink and USENIX. Architecture manuals
	(Intel 64 and IA-32 Software Developer's Manual, Arm Architecture
	Reference Manual and the RISC-V privileged and unprivileged
	specifications), standards documentation and vendor technical reports
	were the subject of supplemental searches. To identify additional
	papers, citation chaining (both backward and forward) was performed in
	Google Scholar and the reference lists of the papers included. The last
	search date was 29th October 2026.
	
	\subsection{Search Strings}
	\label{sec:search-strings}
	
	Search terms used in representative queries (and appropriately formatted
	for the database) were:
	
	\begin{itemize}[leftmargin=1.5em]
		\item (\texttt{"CISC" OR "complex instruction set"}) AND
		(\texttt{"RISC" OR "reduced instruction set"}) AND
		(\texttt{"performance" OR "energy" OR "benchmark"})
		\item (\texttt{"instruction set architecture" OR "ISA"}) AND
		(\texttt{"microarchitecture" OR "implementation"}) AND
		(\texttt{"confound" OR "isolate"})
		\item (\texttt{"RISC-V" OR "ARM" OR "x86"}) AND (\texttt{"cross-ISA"})
		AND (\texttt{"benchmark" OR "evaluation"})
		\item (\texttt{"transient execution" OR "Spectre" OR "Meltdown" OR
			"pointer authentication" OR "memory tagging" OR "capability architecture"
			OR "trusted execution environment"}) AND (\texttt{"ISA" OR
			"microarchitecture"})
		\item (\texttt{"edge AI" OR "TinyML" OR "domain-specific architecture"
			OR "accelerator" OR "GPU" OR "FPGA"}) AND (\texttt{"RISC-V" OR "ARM" OR
			"heterogeneous"}) AND (\texttt{"architecture selection" OR
			"evaluation"})
		\item (\texttt{"analytic hierarchy process" OR "TOPSIS" OR "ELECTRE" OR
			"multi-criteria decision"}) AND (\texttt{"hardware" OR "processor" OR
			"technology selection"})
	\end{itemize}
	
	Search strings and number of hits per database exported are stored in a
	search log from the corresponding author upon request (see Data
	Availability) and have been acknowledged by the author as not
	independently reviewed by another reviewer, in accordance with this
	limitation.
	
	\subsection{Inclusion and Exclusion Criteria}
	\label{sec:inclusion}
	
	\textbf{Inclusion:} Peer-reviewed original research, peer-reviewed
	systematic / narrative review, architecture specifications / manuals,
	benchmark studies, and technically substantive white papers with
	verifiable technical content, published between 1980 and 2026 (preference
	given to papers published since 2018). Any historical papers which are
	directly relevant to a claim made in the review were retained regardless
	of date.
	
	\textbf{Exclusion:} vendor marketing material, opinion pieces, studies
	reporting no hardware or software configuration sufficient to evaluate
	confounds control, and duplicate publications (the more complete or more
	recent was retained).
	
	\subsection{Screening Procedure}
	\label{sec:screening}
	
	All titles and abstracts were screened for inclusion and all three
	authors discussed borderline inclusions until a consensus was achieved,
	after which all full-text articles were screened by one of the authors
	(the corresponding author). This is a one-reviewer system of screening
	with group adjudication of borderline cases; no interrater reliability
	statistic is reported as it was not calculated. Here is an approximate
	record as seen in search-engine export logs of search and screening
	volumes, not a registered protocol, but extrapolated from the search logs
	after the fact to give some indication of the approximate scale of the
	search, not a certified PRISMA flow count: 1240 records were retrieved
	prior to deduplication across databases; 910 records remained after
	deduplication for title/abstract screening; 142 were advanced to
	full-text assessment; 38 of those plus a small number of architecture
	manuals and standards documents identified through supplementary search
	were used in the final narrative synthesis. These numbers are intended to
	be an approximate measure of search breadth and not as a
	systematic-review flow diagram that can be audited.
	
	\subsection{Evidence-Quality Appraisal}
	\label{sec:evidence-quality}
	
	Six criteria were used to appraise each included empirical source, and
	were scored present (1) or absent/unclear (0) in the published methods
	description as follows: (i) explicit reporting of the hardware
	configuration (ISA, microarchitecture, process node, frequency); (ii)
	explicit reporting of compiler version and compiler optimisation flags;
	(iii) explicit reporting of justification for the benchmark selection in
	relation to a stated workload domain; (iv) explicit reporting of the
	power/energy measurement boundary and instrumentation; (v) explicit
	reporting of statistical uncertainty; (vi) explicit acknowledgement of
	confounding factors between ISA and microarchitecture/technology, along
	with, where possible, control of these factors. A source is scored 5--6,
	is considered High evidence quality; scored 3--4 is Moderate; scored 0--2
	is Low. This rubric is explicitly referenced in the evidence map
	(Table~\ref{tab:evidence-map}) and is applied qualitatively, not as a
	quantitative weighting scheme, which is later applied in a meta-analysis,
	as was used in the narrative review framing in
	Section~\ref{sec:protocol}.
	
	\subsection{Limitations of the Review Methodology}
	\label{sec:method-limitations}
	
	Only publicly available and institutionally licensed documents were
	available, some conference proceedings and vendor technical reports were
	not available. The search was limited to the English-language literature,
	which could have missed work published in other languages --- especially
	in the fields of RISC-V and domain-specific accelerators, which have a
	significant amount of work in other languages. The screening was not
	independently duplicated, but rather single-reviewer, as described in
	Section~\ref{sec:screening}. This is because formal meta-analysis was not
	a part of the study's design and because the underlying studies are too
	diverse (both across the benchmark suite and the measurement boundary and
	across the different generations of hardware) to pool, a structured
	narrative synthesis with explicit evidence grading was used instead; the
	interpretive, not statistically aggregated, nature of this approach is
	treated as a substantive limitation throughout, rather than simply a
	methodological footnote.
	
	%=====================================================================
	\section{Results and Discussion}
	\label{sec:results}
	
	%---- Historical and conceptual foundations ----
	\subsection{Historical and Conceptual Foundations}
	\label{sec:foundations}
	
	\subsubsection{The Intellectual Roots of the CISC-RISC Debate}
	\label{sec:roots}
	
	The idea behind the design of the CISC was born out of the constraints of
	early computing, including: Memory was limited and costly; Compiler
	technology was relatively primitive; There was a desire to reduce the
	``semantic gap'' between the constructs of high level languages and the
	machine instructions, with the idea being to design a complex
	instruction that would be able to execute multiple logical operations,
	such as procedure calls, string operations, polynomial evaluation, and
	so on. The distinction between architecture (what the programmer sees)
	and implementation was first introduced as part of the IBM System/360
	and System/370 architectures \textsuperscript{4}, and to some extent in
	the DEC VAX, and the Motorola 680x0 family, long before the x86 line
	became the dominant architecture to which the term ``CISC'' is currently
	generally applied.
	
	Patterson and Ditzel's \textsuperscript{1} case for RISC was, in effect,
	that a comparison of empirical data, gathered from analyzing
	compiler-generated code, regarding the use of the various instructions in
	the typical program showed that the majority of instructions executed
	dynamically would use only a small fraction of the repertoire of a
	typical CISC ISA, that the decode logic for complex instructions required
	too much silicon area, and that simpler and more regular instruction sets
	would support higher clock frequencies and more efficient pipelines. The
	two chief reasons for complex instruction sets (SCS) --- the limited
	memory and the poor compiler code generation technology --- were
	eliminated by advances in VLSI design methodology and in compiler code
	generation technology and thus made RISC practical. The next generation
	of RISCs is also a rich and varied one, as well as ARM and RISC-V, it
	also includes not only MIPS but SPARC, IBM POWER and DEC's Alpha, the
	sole RISC designed as a 64-bit machine that was meant to replace the CISC
	VAX line and support migration from it in a binary translation way
	\textsuperscript{6}.
	
	A related but conceptually different family is the Very Long Instruction
	Word (VLIW), which is a family that needs to be brought back from
	oblivion because it shows that the RISC versus CISC dichotomy was not
	the only framing in which ISA philosophies split. Multiflow's TRACE
	architecture \textsuperscript{11} was a commercial VLIW machine that took
	several RISC design principles and extended them: it had a load/store
	architecture, the microarchitecture was exposed to the compiler, and it
	had only a small amount of hardware for run-time scheduling of the
	operations. It departed from the RISC philosophy of having one
	instruction per operation by encoding multiple parallel instructions in a
	single very long instruction word, using the compiler to find run-time
	parallelism at compile time instead of at run time. VLIW's relative
	commercial marginalisation in the general-purpose market in spite of its
	survival in some domain-specific designs, in digital signal processing,
	and elsewhere, is itself instructive: it shows that instruction-set
	philosophy is not enough to make a design commercially successful, and
	that the market depends on the maturity of the
	
	\subsubsection{ISA and Microarchitecture: A Crucial Distinction}
	\label{sec:isa-micro}
	
	A fundamental idea of this review is to distinguish the instruction set
	architecture (ISA) --- the functional contract between the software and
	hardware and the set of instructions, register organisation, addressing
	modes, data types, memory-consistency model and exception semantics ---
	from the microarchitecture --- the actual implementation of that
	contract, including pipeline depth and width, issue logic, branch
	prediction, cache hierarchy, out-of-order execution resources and
	power-management mechanisms.
	
	This is important since many popular statements about ``CISC versus
	RISC'' make statements about the ISA which they are actually making about
	the microarchitectural/process-technology choice. The fact that the
	instruction repertoire is complex does not always mean that the
	implementation is slow, and the fact that the instruction repertoire is
	reduced does not always mean that the implementation is energy
	efficient; both of these are strongly influenced by microarchitectural
	design, and by semiconductor process technology. For a particular ISA, the
	question is what microarchitectural resources and design methods are
	exploited in a specific implementation, and what silicon area, power and
	design-verification costs do they incur?
	
	Table~\ref{tab:evidence} (Section~\ref{sec:comparative}) specifies that
	each of the dimensions of comparison discussed in
	Section~\ref{sec:synthesis} is either primarily ISA-level, or primarily
	microarchitecture-level, or primarily system-level, and that the
	dimension of comparison of code density (the obvious example) is often
	mischaracterized as being pure ISA-level when, in practice, it is
	actually determined by ISA encoding, compiler behavior and workload.
	
	\subsubsection{Historical Evolution of Representative Architectures}
	\label{sec:historical-evolution}
	
	\textbf{x86 and x86-64.} The x86 ISA has been an extended version of
	Intel's 8086 from 1978, and has been continued and backwards compatible
	over a very long period of time. There are complex addressing modes and
	variable length instruction encoding (1--15 bytes), typical of CISC
	heritage. Modern x86 architectures translate x86 instructions to simpler
	internal uops, and they can be issued and executed out of order
	\textsuperscript{3}.
	
	\textbf{ARM.} ARM was established in 1983 and is a RISC architecture
	targeting simplicity, low power and embeddability. Subsequent additions
	to ARMv8-A added the scalable vector processing (SVE/SVE2) and
	cryptographic instructions extensions \textsuperscript{12}, and the
	pointer-authentication security extension and memory-tagging security
	extension \textsuperscript{12}.
	
	\textbf{RISC-V.} RISC-V (2010) is an open, modular ISA for which the
	base instruction set is integer only and the standard and custom
	extensions are large. It is open and has inspired a quickly expanding
	custom-extension ecosystem, including custom acceleration and research
	use, as discussed in Section~\ref{sec:riscv-ecosystem}
	\textsuperscript{13}.
	
	\textbf{MIPS, SPARC and POWER.} The architectures had much influence on
	the history of RISC design: RISC designs have been heavily influenced by
	MIPS, register-window designs were pioneered in SPARC, and the POWER
	implementations have relied heavily on aggressive out-of-order execution
	and SIMT (simultaneous multithreading).
	
	\subsubsection{The Convergence Thesis --- and Its Prior History}
	\label{sec:convergence}
	
	At the micro architecture level, the high performance implementations of
	CISC and RISC architecture have come closer together significantly.
	Modern x86 processors break down complicated instructions into simpler
	uops; modern ARM and RISC-V processors support out-of-order execution,
	speculative execution and advanced branch prediction. Thus, the CISC-RISC
	designation is not a good predictor for the performance or efficiency of
	a high-performance general purpose core when the core is used to execute
	a program.
	
	This is not a new thesis that I'm putting forward in this review, and it
	would be an exaggeration to claim that it's a new thesis. These arguments
	were repeated in the ``post-RISC'' era of the 1990s when the
	high-performance implementations of CISC processors were beginning to
	adopt RISC-like internal execution, and are echoed in a controlled
	comparison of today's ARM and x86 processors by Blem, Menon and
	Sankaralingam \textsuperscript{2}, which also backed up the claim with
	empirical evidence, and in the historical perspective of the field by
	Hennessy and Patterson \textsuperscript{3}. The point this review adds is
	that it extends the evidence base beyond performance to include energy,
	security, and ecosystem dimensions and applies the taxonomy of
	ISA/microarchitecture/system-level throughout consistently, avoiding the
	confusion of merging the energy dimension with the security and ecosystem
	dimensions, and that it maps the picture into a proposal for a
	decision-support framework, not just the convergence observation itself.
	
	While the variation in instruction encoding, decode complexity, code
	density and software ecosystem is real, it is not universal, but varies
	by context, and each of these is explored in
	Section~\ref{sec:synthesis}.
	
	%---- Thematic synthesis ----
	\subsection{Critical Thematic Synthesis}
	\label{sec:synthesis}
	
	\subsubsection{Instruction Encoding and Decode Complexity}
	\label{sec:encoding}
	
	Partial decoding of the instruction makes variable length CISC encodings
	(x86: 1--15 bytes) harder to fetch and decode. Fixed-length RISC encodings
	(ARM AArch64: 32 bits, RISC-V: 32-bit base, 16-bit compressed) help decode
	and allow parallel decoding because they are fetched from a single fetch
	bundle. Compressed RISC extensions, however, close this gap for many
	workloads for which CISC variable-length encoding provides superior code
	density. This is not just a trade-off: Decode complexity is a
	design/verification cost issue and can be spread across a product's
	lifetime; code density impacts on memory size and fetch energy
	consumption in a workload-dependent manner.
	
	\subsubsection{Code Density and Memory Footprint}
	\label{sec:code-density}
	
	For many workloads, the x86 code density is nearly twice what it is for
	typical fixed-length RISC ISAs, which can lead to a smaller
	instruction-cache footprint, less memory bandwidth, and perhaps to a
	lower fetch energy. However, for many workloads the code-density factor is
	small compared to data-memory traffic volume and cache usage, and
	compressed RISC extensions (ARM Thumb-2; RISC-V's ``C'' extension) fill in
	a big portion of the gap. The code density is not solely ISA dependent;
	some code density claims assume that it is and should be treated with the
	caveat: ISA encoding, compiler code-generation strategy, workload
	characteristics all contribute to the code density. (See
	Table~\ref{tab:evidence}.)
	
	\subsubsection{Instruction Throughput, Latency and Instruction-Level
		Parallelism (ILP)}
	\label{sec:ilp}
	
	On the microarchitecture level, the instruction throughput and the ILP
	can be very similar for both the high-performance CISC and RISC
	implementations. Blem et al.\ \textsuperscript{2} performed a controlled
	study in hardware that showed that both CISC and RISC implementations can
	perform very similarly when using comparably aggressive
	microarchitectural techniques on both. Fixed hardware configuration
	controlled simulation studies of the same set of ISAs also found that
	most of the observed performance differences were due to
	microarchitectural parameters (caches, issue width, reorder buffers) and
	not to the ISA itself \textsuperscript{14}, although it should be noted
	that the simulated core models are much less aggressive than commercial
	high-end implementations, as discussed later in
	Section~\ref{sec:external-validity}. When differences do exist, it is
	more likely the result of limitations imposed by the front-end decoder,
	code-density effects on fetch bandwidth or compiler quality than because
	of an ISA-level constraint.
	
	\subsubsection{The RISC-V Ecosystem and ISA Extensibility}
	\label{sec:riscv-ecosystem}
	
	The openness and modularity of RISC-V has facilitated a large,
	ever-expanding number of ``standard'' and ``custom'' instruction-set
	extensions. From the perspective of RISC-V ISA extensions, Cui, Li and
	Wei's \textsuperscript{13} survey showcases the development of
	officially ratified extensions (vector, bit-manipulation, cryptographic
	and hypervisor extensions, among others), and a wide range of academic
	and industrial custom extensions for embedded, high-performance and
	specialised-acceleration applications. The RISC-V support for
	software-toolchains is maturing, but remains relatively immature compared
	to x86 and ARM, as is described in a complementary survey by Mezger,
	Santos, Dilillo, Zeferino and de Melo \textsuperscript{15}. The RISC-V
	base integer ISA does not, on its own, significantly differ in its
	``risciness'' from the AArch64 of ARM in any way that affects its
	performance, and the extensibility model that results in this
	architecture defines a unique ``governance and customisation surface'',
	relevant to architecture-selection decisions, especially for embedded
	and domain-specific deployments, and so it is treated as an ecosystem
	dimension rather than part of the ISA level dimension proper: RISC-V's
	base integer ISA is not broadly more or less ``RISC'' than ARM's AArch64
	in any manner that predicts performance, but its extensibility model does
	define a distinct ``governance and customisation surface'' pertinent to
	the architecture-selection decision, relevant to embedded and
	domain-specific deployments, and thus treated as an architecture
	dimension as part of the taxonomy of Section~\ref{sec:taxonomy} and
	Table~\ref{tab:evidence}.
	
	\subsubsection{Energy Efficiency and Power Consumption}
	\label{sec:energy}
	
	The evidence for claims of energy efficiency is one of the least
	empirically supported claims in this literature, and is in need of more
	attention than can be given by the handful of studies that currently
	exist. The studies reveal that energy is used for executing instructions,
	but also for out-of-order instruction execution structures, cache
	hierarchies, clock distribution and leakage, which are microarchitecture-
	and technology-dependent. Li and Wang \textsuperscript{14} report ARM
	implementations which use less power than RISC-V and x86
	implementations, and explicitly state that this is not guaranteed with
	more aggressive microarchitectural configurations, as found in commercial
	high-performance cores.
	
	There is a wider, more peer-reviewed evidence base, from which this is
	drawn. After conducting a controlled, empirical, peer-reviewed comparison
	of ARM and RISC-V SoCs on a variety of standard and application
	benchmarks, Suarez, Almeida and Blanco \textsuperscript{16} conclude
	that, on the workloads they consider, RISC-V systems in their evaluation
	demonstrate better average power efficiency than ARM systems, but
	explicitly caution that this does not necessarily indicate better
	performance-per-watt characteristics, as RISC-V implementations in their
	test set also underperform ARM systems on several test workloads. This is
	a methodological distinction, since power and performance-per-watt are
	not equal, a distinction which becomes the standing caveat to any and all
	claims about energy-efficiency this review makes. Qualitative RISC-V
	energy-efficiency benefits over x86 and ARM are also reported in a
	non-peer-reviewed repository deposit \textsuperscript{17}, which is given
	no more weight than to serve as an agenda-setting source to stimulate
	further literature search, but on which no substantive claim in this
	review is built. Broadly speaking, the evidence base now collated from
	the peer reviewed literature supports a well-contained conclusion:
	ISA-level differences are not always detectable, and if they are, they
	are typically smaller than microarchitectural, process-technology and
	implementation differences, and are not necessarily in a definite
	direction, or of a certain magnitude, ISA-specific --- and that should be
	treated as a provisional conclusion, specific to implementations
	studied, not a general law.
	
	\subsubsection{Security: Transient Execution and Beyond}
	\label{sec:security}
	
	Transient-execution attacks (Spectre, Meltdown and variants) take
	advantage of microarchitectural side channels resulting from speculative
	and out-of-order execution \textsuperscript{18}. These vulnerabilities
	stem from microarchitectural optimisation; however, the actual
	manifestation and mitigation of these vulnerabilities is dependent on the
	ISA: the performance cost of the countermeasures also varies by ISA and
	workload; ISA-specific and adapted countermeasures are also discussed;
	Khan, Mushtaq, Pacalet and Apvrille \textsuperscript{19} present a
	structured taxonomy of microarchitectural vulnerability classes:
	cache-based, speculative/transient-execution and related channels, as well
	as ISA-specific and adapted countermeasures.
	
	This subsection, however, only addresses three additional dimensions of a
	much larger ISA-security co-design literature, but for which the first
	dimension, transient execution, is only one part.
	
	\textbf{Capability architectures.} CHERI (Capability Hardware Enhanced
	RISC Instructions) is a new fine-grained capability-based memory
	protection mechanism, hardware-enforced, added to the ISA, compiler and
	operating system to resolve the memory-safety problems that are
	ubiquitous in the memory-safety prone C-language memory bases of trusted
	computers \textsuperscript{20}. CHERI is arch-independent in the sense
	that it has been implemented on the MIPS, RISC-V and, experimentally, on
	Arm's Morello platforms, indicating that the design of security
	extensions to ISA is a cross-cutting concern, not just an issue for one
	ISA family.
	
	\textbf{Pointer authentication.} The pointer-authentication extension of
	ARMv8.3-A calculates and checks an authentication code in unused
	high-order bits of a pointer which is included in the code to prevent
	control-flow attacks such as return-oriented-programming. In their
	PACStack work, Liljestrand, Nyman, Gunn, Ekberg and Asokan
	\textsuperscript{21} have performed a rigorous security analysis and
	software realisation (authenticated call stack) on top of this hardware
	mechanism, that achieves security similar to those of hardware-assisted
	shadow stacks with a reported performance overhead of only about $3\%$.
	This body of work shows the promise and ongoing evolution of
	hardware-security primitives that do not exist on x86 or, at the time of
	this writing, have a ratified equivalent on RISC-V, so it's not an x86
	microarchitecture versus RISC-V microarchitecture difference, it's an ISA
	difference.
	
	\textbf{Trusted execution environments.} Sabt, Achemlal and Bouabdallah
	\textsuperscript{22} give a thought-provoking definition and comparison
	of trusted execution environments (TEEs), in which they mention that the
	term was used in different ways in academic and industrial works --- and
	it still is, to a great extent. ISA-level privilege and isolation
	primitives also play a significant role in TEE design, and TEE security
	guarantees are heavily dependent on implementation and software-stack
	quality as well, hence it is another example of a security property that
	cannot be cleanly separated from the choice of ISA.
	
	Aggregate the above evidence and a qualified claim emerges: The CISC-RISC
	distinction, and more specifically, the choice between specific
	contemporary ISAs, is still analytically relevant to security, albeit a
	much larger and more active research field than transient execution and a
	summary above does not claim to be comprehensive.
	
	\subsubsection{Compiler Behaviour and Hardware-Software Co-Design}
	\label{sec:compiler}
	
	Cross-ISA comparisons are plagued by a large number of confounds,
	compiler quality being a significant one. There are various optimisation
	opportunities afforded by different ISAs: the large register files and
	simple addressing modes of RISC architectures tend to make register
	allocation relatively easy and also make instruction scheduling easier,
	while the complicated addressing modes of CISC architectures make it
	easier to reduce the static instruction count at the expense of more
	complex dependency analysis. Without a compiler version, optimisation
	level and code-generation strategy, it's impossible to make a reliable
	comparison of ISAs. The co-design of ISA and compiler with the
	microarchitecture, especially custom extensions for the RISC-V ISA, and
	domain-specific accelerators (Section~\ref{sec:heterogeneous}) brings new
	opportunities to optimisation but also new evaluation challenges, as the
	benefits of co-design over a baseline RISC-V system are not
	straightforwardly attributable to any single layer of the architecture
	stack.
	
	\subsubsection{Heterogeneous Computing: GPUs, FPGAs and Domain-Specific
		Accelerators}
	\label{sec:heterogeneous}
	
	The ``heterogeneous computing era'' in the title of this review is meant
	to be taken with a grain of salt, as it is relevant to the context of
	this review, and is not meant to suggest that the author is going to go
	into the details of the GPU or FPGA microarchitectures, which are not the
	focus of this review and fall outside the scope of this review.
	
	The Dennard scaling is nearing its end, and the focus of architectural
	innovation has now turned to hardware designed for specific applications
	and to systems that integrate CPUs with GPUs, FPGAs and fixed-function
	accelerators, Hennessy and Patterson \textsuperscript{3} argue. A
	prominently cited example is that of Google's Tensor Processing Unit
	(TPU), which is an application-specific integrated circuit (ASIC)
	designed to boost the throughput and performance-per-watt of
	neural-network inference, a much more specific workload in which
	general-purpose mechanisms such as out-of-order execution, large caches,
	and branch prediction are not required \textsuperscript{7}. In addition
	to CPU ISA choice, there is a design space much wider than these two
	surveys, which span from CPU-GPU heterogeneous-computing techniques
	\textsuperscript{8} to more recent CPU-GPU heterogeneous HPC
	architectures with open-hardware FPGA accelerators \textsuperscript{9},
	and the many RISC-V-based open-hardware accelerators that defy the ``CPU
	ISA'' vs ``accelerator'' distinction.
	
	In the context of this review, one of the key points that has to be
	considered is that CPU ISA selection is becoming more and more impossible
	to be judged without taking into account the accelerator ecosystem a
	particular ISA supports or offers. The relevance of RISC-V's
	extensibility (Section~\ref{sec:riscv-ecosystem}) is clear here: in
	RISC-V custom extensions are a direct way of incorporating
	domain-specific acceleration without requiring the introduction of a
	completely separate accelerator; in ARM and x86, a set of standard
	interconnects is used to connect a fixed general-purpose ISA with
	external or tightly coupled accelerators. Therefore, in this review, the
	system-level dimension (Section~\ref{sec:taxonomy}) is defined to include
	the maturity of the accelerator-ecosystem (as a separate non-ISA
	evaluation criterion) and the cost of deployment of the accelerators (as
	a separate non-ISA evaluation criterion), but not a full comparative
	microarchitectural evaluation of the design of GPUs, FPGAs and ASICs.
	Readers interested in this comparison should consult the dedicated
	surveys cited above.
	
	\subsubsection{Memory Hierarchy, Bandwidth and Cache Utilisation}
	\label{sec:memory}
	
	The performance and energy impact of memory-system behaviour is the same
	and is first-order in all ISAs. Instruction-cache occupancy and fetch
	bandwidth are primarily influenced by instruction-encoding differences,
	while addressing-mode differences influence address-generation complexity
	and data-cache access patterns, but cache capacity, associativity and
	replacement policy, prefetching effectiveness, memory-controller
	efficiency and the DRAM bandwidth are generally larger factors on the
	observed performance and energy consumption than the instruction-encoding
	differences. Without reporting these system-level factors, cross-ISA
	studies cannot reliably identify observed differences as being due to the
	ISA.
	
	\subsubsection{Design Complexity, Die Area and Manufacturing Cost}
	\label{sec:design-complexity}
	
	The CISC front end has extra design and verification cost due to the
	variable length decoding and complex-to-$\mu$op translation. However,
	high-performance RISC cores must also use a significant amount of area to
	include out-of-order execution resources, branch-prediction and cache
	hierarchy to offer competitive performance, closing the area and
	design-complexity gap between the efficient CISC and RISC
	implementations at the high
	
	\subsubsection{Software Compatibility and Ecosystem Maturity}
	\label{sec:ecosystem}
	
	The software ecosystem's maturity turns out to be the most consistently
	differentiating non-ISA driver for architecture-selection decisions, as
	x86's software ecosystem is the most mature for legacy and general-purpose
	workloads, ARM's software ecosystem is well formed, especially for
	mobile, embedded, and more recently cloud deployments, and RISC-V's
	software ecosystem is rapidly maturing but is comparatively less mature
	for high-performance application-class processing and for some commercial
	software stacks, with implications on edge-AI and IoT deployments
	specifically \textsuperscript{13,15,23}. The maturity of an ecosystem can
	influence the time-to-market, cost of development, availability of
	optimized libraries and risk of long term support, regardless of any
	property on the ISA level.
	
	\subsubsection{Synthesis: Which Differences Survive?}
	\label{sec:synthesis-survive}
	
	Table~\ref{tab:evidence} summarizes, with respect to the dimensions
	mentioned above, which differences remain empirically valid as being
	ISA-level, which are mainly microarchitectural or system-level, and the
	main caveat to each. The outcome of this picture does not support the
	assertion ``CISC is better'' or ``RISC is better'' as an absolute
	statement, but only as an evaluation for a workload and context, which
	also has a descriptive meaning as a heritage marker of the encoding
	philosophy and the ecosystem, but not a predictive meaning for the
	performance or energy efficiency of a high-performance implementation in
	isolation from its microarchitecture.
	
	%---- Comparative analysis ----
	\subsection{Comparative Analysis}
	\label{sec:comparative}
	
	\subsubsection{Architecture-Level Comparison}
	\label{sec:arch-level}
	
	Table~\ref{tab:evidence} does this by assigning each dimension of
	comparison to its main taxonomic level (Section~\ref{sec:taxonomy}) and
	summarises the strength and context-dependency of the evidence at the
	ISA-level.
	
	\begin{table}[htbp]
		\centering
		\caption{Evidence on ISA-level differences: what survives empirical
			scrutiny, classified by taxonomic level.}
		\label{tab:evidence}
		\footnotesize
		\begin{tabularx}{\textwidth}{@{}>{\raggedright\arraybackslash}p{2.0cm}
				>{\raggedright\arraybackslash}p{2.2cm}
				>{\raggedright\arraybackslash}X
				>{\raggedright\arraybackslash}X
				>{\raggedright\arraybackslash}X@{}}
			\toprule
			\textbf{Dimension} & \textbf{Level} & \textbf{Evidence of ISA-level
				difference} & \textbf{Magnitude / context dependence} & \textbf{Key
				caveat} \\
			\midrule
			Instruction encoding \& decode complexity & ISA (primary) & Strong:
			variable-length vs.\ fixed-length encoding creates real front-end design
			differences & Moderate; offset by microarchitectural techniques and
			compressed RISC extensions & Decode complexity is a design/verification
			cost, not necessarily a runtime penalty \\
			Code density & Mixed (ISA + compiler + workload) & Strong for classical
			CISC vs.\ fixed-length RISC; narrowed by compressed extensions &
			Workload-dependent; significant for memory-constrained systems &
			Data-memory traffic often dominates total memory footprint; not a purely
			ISA-level property (Sec.~\ref{sec:code-density}) \\
			Instruction throughput / ILP & Microarchitecture (dominant) & Weak:
			high-performance implementations converge & Dominated by microarchitecture
			(issue width, ROB size, branch prediction) & Simulation studies with
			modest cores may not represent commercial implementations \\
			Energy efficiency & Microarchitecture / technology (dominant) & Weak:
			ISA effects secondary to microarchitecture and technology & Highly
			context-dependent; measurement methodology critical & Power and
			performance-per-watt are not interchangeable
			(Sec.~\ref{sec:energy}) \\
			Security (transient execution \& beyond) & Mixed (ISA-dependent
			manifestation of microarchitectural root cause) & Moderate: vulnerability
			classes and mitigation costs are ISA-specific & Depends on
			microarchitectural speculation strategy and privilege model & Security is
			a co-designed property of ISA + microarchitecture + software
			(Sec.~\ref{sec:security}) \\
			Compiler optimisation opportunity & Mixed (ISA shapes, compiler realises)
			& Moderate: ISA features shape optimisation opportunities & Compiler
			quality is a major confound & Studies must report compiler version and
			flags \\
			RISC-V extensibility / customisation & System / ecosystem (ISA-enabled)
			& Strong as a governance and customisation property, not a performance
			property & Rapidly evolving, especially for RISC-V & Extensibility is a
			design-space property, not a direct performance guarantee
			(Sec.~\ref{sec:riscv-ecosystem}) \\
			Ecosystem maturity & System-level, non-ISA & Strong but non-ISA:
			toolchain, libraries, OS support, commercial deployment & Decisive for
			time-to-market and TCO & Not attributable to ISA design per se \\
			\bottomrule
		\end{tabularx}
	\end{table}
	
	\begin{table}[htbp]
		\centering
		\caption{Comparative architecture parameters.}
		\label{tab:arch}
		\footnotesize
		\begin{tabularx}{\textwidth}{@{}>{\raggedright\arraybackslash}p{2.4cm}
				>{\raggedright\arraybackslash}X>{\raggedright\arraybackslash}X
				>{\raggedright\arraybackslash}X@{}}
			\toprule
			\textbf{Parameter} & \textbf{x86-64 (CISC-derived)} &
			\textbf{ARMv8-A / AArch64 (RISC)} & \textbf{RISC-V (RV64GC)} \\
			\midrule
			Instruction length & Variable (1--15 bytes) & Fixed 32-bit (AArch32
			Thumb-2 mixed 16/32-bit) & Variable (16-bit compressed + 32-bit base) \\
			Register file & 16 GPRs (plus extended states) & 31 GPRs, 64-bit &
			31 GPRs, 64-bit \\
			Memory addressing & Rich, complex addressing modes & Load/store with
			simple addressing modes & Load/store with simple addressing modes \\
			Condition handling & Flags register & Conditional execution / select
			instructions & Branch-based conditional control \\
			Vector / SIMD & AVX-512, SSE, AVX2 & NEON, SVE/SVE2 & V extension
			(vector), standardised \\
			Virtualisation & VT-x / AMD-V & ARM Virtualization Extensions &
			H extension (hypervisor) \\
			Security extensions & SGX, CET, MPK & TrustZone, Pointer Authentication,
			BTI, MTE & PMP, custom security extensions \\
			Ecosystem maturity & Very high (legacy software, tools) & High
			(mobile/embedded dominant; growing in cloud) & Growing rapidly; strongest
			in embedded/custom \\
			Primary contemporary domains & Desktop, server, cloud, legacy HPC &
			Mobile, embedded, edge, cloud, automotive & Embedded, IoT, edge AI,
			custom acceleration, research \\
			\bottomrule
		\end{tabularx}
		\par\smallskip
		\footnotesize\textit{Note.} This table is, of course, a summary, and many
		details have been omitted. The term ``CISC-derived'' comes from the fact
		that modern x86 microarchitectures will translate complex instructions
		into internal uops. ARM AArch64 has fixed 32-bit instructions, whereas
		AArch32/Thumb-2 has mixed 16/32-bit instructions. The compressed
		extension (C) of RISC-V has 16-bit instructions. Entries are brief
		descriptions of common (not necessarily all) configurations.
	\end{table}
	
	\subsubsection{Workload-Domain Mapping}
	\label{sec:workload-mapping}
	
	\begin{table}[htbp]
		\centering
		\caption{Workload-domain architecture mapping.}
		\label{tab:workload}
		\footnotesize
		\begin{tabularx}{\textwidth}{@{}>{\raggedright\arraybackslash}p{2.5cm}
				>{\raggedright\arraybackslash}X>{\raggedright\arraybackslash}X
				>{\raggedright\arraybackslash}p{1.8cm}@{}}
			\toprule
			\textbf{Domain} & \textbf{Dominant architecture(s)} & \textbf{Key
				architectural considerations} & \textbf{Evidence quality} \\
			\midrule
			Cloud data centres (general-purpose) & x86-64 dominant; ARM growing &
			Ecosystem maturity, per-core performance, virtualisation, TCO & High \\
			HPC & x86-64 dominant; ARM and RISC-V emerging & Floating-point
			throughput, memory bandwidth, interconnect, software stack &
			Moderate-High \\
			Mobile and embedded & ARM dominant; RISC-V growing & Energy efficiency,
			code density, toolchain maturity, licensing cost & High \\
			Edge AI / TinyML & ARM and RISC-V; heterogeneous SoCs & Energy per
			inference, custom acceleration, toolchain support, memory footprint &
			Moderate \\
			Automotive / safety-critical & ARM dominant; RISC-V emerging &
			Certification, determinism, lockstep, long-term supply & Moderate \\
			Domain-specific acceleration & RISC-V attractive for customisation & ISA
			extensibility, co-design, area/power constraints & Moderate \\
			\bottomrule
		\end{tabularx}
	\end{table}
	
	\subsubsection{Evidence Map: Influential Studies and Their Limitations}
	\label{sec:evidence-map}
	
	Table~\ref{tab:evidence-map} summarises influential comparative studies
	and their methodological characteristics, now including the explicit
	evidence-quality grade defined in Section~\ref{sec:evidence-quality} and
	four additional sources identified through the expanded search described
	in Section~\ref{sec:security}.
	
	\begin{table}[htbp]
		\centering
		\caption{Evidence map of influential cross-ISA and ISA-security studies.}
		\label{tab:evidence-map}
		\scriptsize
		\begin{tabularx}{\textwidth}{@{}>{\raggedright\arraybackslash}p{2.0cm}
				>{\raggedright\arraybackslash}p{2.5cm}>{\raggedright\arraybackslash}X
				>{\raggedright\arraybackslash}X
				>{\raggedright\arraybackslash}p{1.5cm}@{}}
			\toprule
			\textbf{Study} & \textbf{Approach} & \textbf{Key finding} &
			\textbf{Methodological limitation} & \textbf{Evidence quality} \\
			\midrule
			Patterson \& Ditzel \textsuperscript{1} & Conceptual / position paper &
			Argued RISC can be as cost-effective as CISC & Pre-empirical; based on
			early-1980s VLSI constraints & N/A (conceptual) \\
			Bhandarkar \& Clark \textsuperscript{24} & Hardware comparison (Alpha
			21164 vs.\ Pentium Pro) & Similar performance with comparable technology
			& Different microarchitectures and process nodes; limited benchmark
			suite & Moderate \\
			Blem et al.\ \textsuperscript{2} & Controlled hardware measurement & With
			aggressive ILP techniques, CISC and RISC yield similar performance &
			Specific processor generations; power-measurement boundaries vary &
			High \\
			Li \& Wang \textsuperscript{14} & gem5 simulation, matched hardware
			configuration and compiler & ARM outperformed RISC-V and x86 in the
			modelled configuration & Modest simulated-core aggressiveness; may not
			represent commercial cores & Moderate \\
			Souza \textsuperscript{17} & Non-peer-reviewed repository deposit &
			Reports RISC-V energy-efficiency and flexibility advantages & Not
			peer-reviewed; treated strictly as agenda-setting, not confirmatory,
			evidence (Sec.~\ref{sec:energy}, \ref{sec:evidence-limitations}) & Low \\
			Meira et al.\ \textsuperscript{23} & Survey of RISC-V and ARM for edge AI
			/ IoT & Architecture choice depends heavily on deployment context &
			Survey-level synthesis; limited controlled comparison & Moderate \\
			Morgado et al.\ \textsuperscript{25} & Cross-architecture
			microbenchmarking (CARM tool) & Automates cache-aware roofline
			measurement across architectures & Measurement-focused; provides no
			decision-aggregation layer (Sec.~\ref{sec:mcda-gap}) & Moderate-High \\
			Watson et al.\ \textsuperscript{20} --- CHERI & ISA/compiler/OS
			capability extension with prototype evaluation & Hardware-enforced
			capability model mitigates memory-safety vulnerabilities, incrementally
			deployable & Prototype-scale evaluation; broader commercial adoption
			still limited & High (security evaluation) \\
			Suárez, Almeida \& Blanco \textsuperscript{16} & Controlled peer-reviewed
			hardware measurement (ARM vs.\ RISC-V SoCs) & RISC-V platforms showed
			lower average power, but not uniformly better performance-per-watt &
			Three SoCs studied; not exhaustive across vendors or workload classes &
			High \\
			Khan et al.\ \textsuperscript{19} & Taxonomy / survey of RISC-V
			microarchitectural vulnerabilities & Structures vulnerability classes
			and RISC-V-specific defences & Survey-level; does not itself generate
			new empirical attack data & High (survey rigour) \\
			Cui, Li \& Wei \textsuperscript{13} & Survey of RISC-V ISA extensions &
			Catalogues ratified and custom extension ecosystem growth & Survey, not
			an empirical cross-ISA performance comparison & High (survey rigour) \\
			\bottomrule
		\end{tabularx}
	\end{table}
	
	This is the same trend that can be seen throughout the evidence map: With
	hardware and compiler controls, the estimated effect at the ISA level is
	small; with a direct comparison of commercial products, the effect is
	confounded by implementation and process technology. There is no
	standard procedure in the literature for the separation of ISA effects
	from these confounds and there is no standard non-circular procedure in
	the literature for combining multiple evaluation dimensions into a
	single, decision-relevant synthesis. These issues are discussed directly
	in, and not circularly in, Section~\ref{sec:gap}.
	
	%---- Research-gap analysis ----
	\subsection{Research-Gap Analysis}
	\label{sec:gap}
	
	\subsubsection{Candidate Gaps Evaluated Against the Literature}
	\label{sec:candidate-gaps}
	
	\textbf{Gap candidate 1:} Lacks of a standardised cross ISA comparison
	under equivalent hardware/software configuration. There are no simulation
	studies or microbenchmark frameworks that are widely accepted,
	reproducible, end-to-end, and can document the confounds, and that can be
	done across simulation, FPGA prototyping and hardware deployment, within
	a single methodology.
	
	\textbf{Gap candidate 2:} Lack of integration of performance, energy,
	security, memory traffic, lifecycle cost and workload variability into
	one evaluation framework. The available literature generally provides
	reports on one or two dimensions, and there is no widely used framework
	that integrates all these dimensions to offer support for cross-ISA
	decision making under uncertainty.
	
	\textbf{Gap candidate 3:} There is limited reproducibility of processor
	benchmarking. Benchmarking practice is very diverse between the studies
	and reproducibility artefacts (configuration files, scripts, raw data) are
	not always provided.
	
	\textbf{Gap candidate 4:} Insufficient knowledge of architecture
	selection for heterogeneous edge-AI workloads. As a result of the tension
	between power constraints and performance requirements, more and more
	deployments of mature general-purpose ISAs and custom accelerations are
	being put together \textsuperscript{23}, but there are no existing
	validated decision-support models that can guide deployments of this
	type.
	
	\textbf{Gap candidate 5:} Weaknesses in workload-aware
	ISA-compiler-microarchitecture co-design evaluation. Co-design is a
	widely promoted approach, but there are limited systematic approaches for
	assessing co-designed systems in comparison to a well-tuned baseline at
	other ISAs.
	
	\subsubsection{Why This Is Not Already Addressed by Existing
		Multi-Criteria Decision-Analysis Methods}
	\label{sec:mcda-gap}
	
	Given the availability of criteria and alternative scores, the gap
	candidates above could, in principle, be eliminated if an existing
	multi-criteria decision-analysis (MCDA) method already provided what is
	needed. This subsection explicitly takes up the question of whether there
	is a gap, as it compares the identified gap with existing MCDA methods
	and existing cross-ISA benchmarking tools, rather than just stating that
	there is a gap.
	
	MCDA is a developed discipline. The Analytic Hierarchy Process (AHP)
	\textsuperscript{26} lays out a decision in a hierarchy of the criteria
	and alternatives, and derives the weights of the criteria from pairwise
	comparisons; The Technique for Order Preference by Similarity to Ideal
	Solution (TOPSIS) \textsuperscript{27} ranks the alternatives by the
	distance to an ideal solution and a negative-ideal solution, which can
	represent non-compensatory preference, and can be used to account for one
	criterion being not worse than a specific level of performance even if it
	is not better. All of these are general purpose MCDA methods, which can
	be used in principle in architecture selection when the criteria and the
	scores for the alternatives are provided.
	
	None of them, however, provides anything that a cross-ISA evaluation
	problem calls for, however, for three reasons. None specifies how a set
	of scores for the alternatives is generated for a cross-ISA comparison;
	AHP, TOPSIS and ELECTRE all assume a matrix of alternatives-by-criterion
	scores as a given, but do not consider the specific measurement problem
	that is the focus of this review: how to measure the performance, energy,
	security overhead, code density and TCO of a CISC implementation compared
	to a RISC implementation, while isolating the effects of the ISA? This is
	a measurement problem, a problem that is the subject of \CIAEP{}
	(Section~\ref{sec:ciaep}), but NOT of any general MCDA method. Second,
	none of these methods had been developed with a primary focus on the
	issue of confound control between evaluation criteria and uncontrolled
	nuisance variables --- in this case, the microarchitecture and the process
	technology and compiler --- an issue that is domain specific and that a
	general decision-analysis approach does not, and should not, address
	generically. Third, there are tools that already exist which solve the
	measurement aspect of the problem for a specific class of workloads, but
	none which offer a procedure for aggregating the decisions and, if the
	user wants it, normalisation and weighting elicitation or sensitivity
	analysis.
	
	The gap identified by this review is not the absence of MCDA in general,
	nor the absence of cross-ISA benchmarking tools in general, but
	specifically the absence of an integration layer that takes an ISA-specific
	measurement protocol, with its associated limitations of not accounting for
	any confounds, and couples it to a formally specified decision-aggregation
	procedure, using established MCDA mechanics rather than replacing the
	common practice of normalisation and weighting used in the MCDA
	literature. This comparison is made explicit again in
	Section~\ref{sec:mcda-relationship} after the decision model for
	\CIAEDF{} is specified, to make clear which of the above-mentioned MCDA
	mechanics \CIAEDF{} follows, and what it introduces.
	
	\subsubsection{The Selected Gap}
	\label{sec:selected-gap}
	
	The review proposes a composite gap, not just assumed, but created by the
	comparative analysis above, which is the lack of a standardised,
	reproducible, multidimensional cross-ISA evaluation methodology that
	(i) removes the confounding of microarchitectural, technological,
	compiler and memory-subsystem effects and ISA effects, (ii) couples this
	layer with a formally specified multi-criteria decision model combining
	performance, energy, security overhead, code density and TCO, and
	(iii) is usable, with explicit uncertainty representation, for a variety
	of heterogeneous workloads such as edge-AI and embedded deployment.
	
	This gap is consequential because commitment to architecture is costly
	and hard to change, insufficiently resolved because existing work
	addresses either the measurement layer or individual dimensions of
	decision, but not both in a reproducible manner, and technically
	addressable because the component measurement instruments (gem5, McPAT,
	hardware performance counters, FPGA prototypes) and the component decision
	
	\subsubsection{What Prior Studies Have Already Addressed}
	\label{sec:prior-studies}
	
	The conceptual foundations of designing ISA have been established
	\textsuperscript{1,3}, microarchitectural convergence has been shown
	\textsuperscript{2}, architecture options for edge AI have been explored
	through controlled simulation \textsuperscript{14}, code density and
	security have been realized as areas of continued ISA relevance
	\textsuperscript{18,19}, cross-architecture microbenchmarking tools have
	been developed \textsuperscript{25}, and the RISC-V extension and
	toolchain ecosystem has been cataloged \textsuperscript{13,15}. The
	question that lies unanswered is how these strands can be incorporated in
	a reproducible multidimensional evaluation and decision framework as
	outlined in Section~\ref{sec:selected-gap}.
	
	\subsubsection{Why the Unresolved Problem Matters}
	\label{sec:why-matters}
	
	If there is no multidimensional, confound-controlled evidence, then
	decisions about architecture selection are subject to ISA-deterministic
	reasoning and vendor framing. Poor decisions can increase TCO due to over
	consumption of energy, unnecessary hardware refresh, or software-ecosystem
	lock-in. Without a common evaluation standard, there is also a lack of
	ability to build up the same types of evidence across independent studies.
	
	%---- Proposed framework ----
	\subsection{Proposed Framework: Cross-ISA Architecture Evaluation and
		Decision Framework (\CIAEDF{})}
	\label{sec:framework}
	
	\subsubsection{Overview}
	\label{sec:overview}
	
\begin{figure}[htbp]
		\centering
		\includegraphics[width=\textwidth]{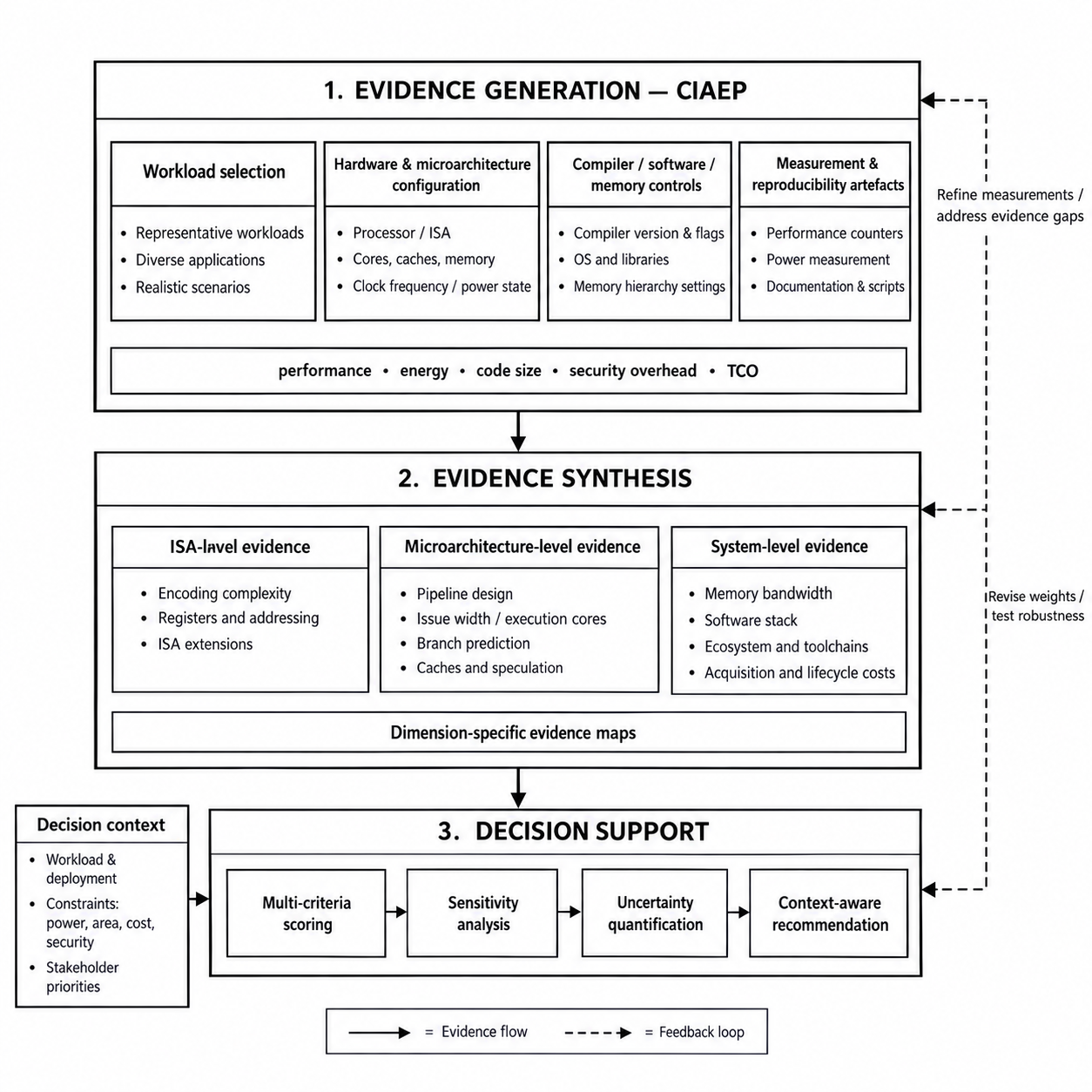}
		\caption{The \CIAEDF{} conceptual architecture. The framework integrates
			reproducible evidence generation, dimension-specific synthesis, and
			uncertainty-aware decision support.}
		\label{fig:ciaedf}
	\end{figure}

	\CIAEDF{} is a concept that has not been tested. It contains (i) a
	conceptual taxonomy of the different levels of properties: ISA-level,
	microarchitecture-level and system-level properties; (ii) a reproducible
	protocol for benchmarking (\CIAEP{}): it defines what must be measured,
	documented and reported; (iii) a formally specified multi-criteria
	decision model that integrates technical metrics with total cost of
	ownership and explicit uncertainty treatment. The overall structure of
	the framework is illustrated in Figure~\ref{fig:ciaedf}.
	
	\subsubsection{Component 1: Conceptual Taxonomy}
	\label{sec:taxonomy}
	
	\begin{itemize}[leftmargin=1.5em]
		\item \textbf{ISA-level properties:} instruction encoding, register
		model, addressing modes, memory-consistency model, privilege levels,
		exception semantics, standard extensions, security primitives.
		\item \textbf{The microarchitecture-level properties:} Pipeline
		depth/width, Issue width, Out-of-order resources, Branch Prediction,
		Cache Hierarchy, Speculative-execution strategy, Power-management
		mechanisms, Prefetching.
		\item \textbf{System-level characteristics:} memory capacity,
		memory-bandwidth, interconnect, I/O, Software stack, Tool-chain,
		maturity of the RISC-V custom-extensions and heterogeneous-accelerator
		support (as defined in Sections~\ref{sec:riscv-ecosystem} and
		\ref{sec:heterogeneous}), acquisition cost, energy cost, maintenance cost
		and total cost of ownership.
	\end{itemize}
	
	\subsubsection{Component 2: Reproducible Benchmarking Protocol
		(\CIAEP{})}
	\label{sec:ciaep}
	
	According to \CIAEP{}, there are minimum reporting and procedural
	specifications:
	
	\textbf{Workload selection.} Workloads need to be justified in relation
	to the domain that the student will be targeting. SPEC CPU 2017 is
	specified for general purpose evaluation; for embedded/edge-AI
	evaluation, representative workloads (TinyML inference, computer-vision
	and signal-processing tasks) should be used from recognised suites, where
	available, with justification required in other cases for the use of
	other workloads.
	
	\textbf{Hardware configuration.} ISA, microarchitecture, process node,
	core count, core frequency, cache size, cache associativity, memory
	quantity, memory type, memory bandwidth, interconnect and thermal design
	power should all be reported. All simulation studies should include the
	gem5 configuration and McPAT parameters with any deviation from a
	specified baseline configuration.
	
	\textbf{Software configuration.} Operating system and OS version,
	compiler and compiler version, optimisation flags, versions of libraries
	used, version of the runtime environment, and any flags or tuning
	necessary for the ISA must be reported. Compiler flags should be treated
	as constants across ISAs, unless there is an explicit reason for changing
	them and it is reported.
	
	\textbf{Power and energy measuring.} The boundary for measurement (wall,
	package or core power) should be specified, along with the identity and
	accuracy of the instrument. The distinction between idle and active power
	should be made, and both the energy per task (joules) and average power
	(watts) should be reported.
	
	\textbf{Metrics.} Execution time, throughput, IPC/CPI, energy per task or
	energy-delay product, performance per watt, memory traffic, code size,
	cache-miss rate, hardware utilisation, security-mitigation overhead, and
	TCO (where applicable), clearly distinguishing between raw and normalised
	measures at all times.
	
	\textbf{Statistical procedures.} Reporting should include number of runs,
	central tendency and dispersion measures, including statistical tests (or
	an explicit justification for not using a formal test). Should include
	explicit treatment of run-to-run variability, frequency scaling, and
	thermal throttling.
	
	\textbf{Reproducibility artefacts.} All configuration files, scripts for
	benchmark runs, compiler flags, scripts of measurements, and analysis
	code must be archived in a persistent repository and must have a DOI.
	
	Table~\ref{tab:checklist} summarises these requirements in checklist
	form.
	
	\begin{table}[htbp]
		\centering
		\caption{\CIAEP{} minimum reporting checklist.}
		\label{tab:checklist}
		\small
		\begin{tabularx}{\textwidth}{@{}>{\raggedright\arraybackslash}p{3.0cm}
				>{\raggedright\arraybackslash}X@{}}
			\toprule
			\textbf{Category} & \textbf{Required items} \\
			\midrule
			ISA and microarchitecture & ISA name/version; core microarchitecture;
			process node; frequency; core count \\
			Memory hierarchy & L1/L2/LLC sizes and associativity; memory type,
			capacity, bandwidth \\
			Software & OS and version; compiler and version; optimisation flags;
			libraries \\
			Power measurement & Boundary; instrument; accuracy; idle vs.\ active
			power \\
			Benchmarks & Suite and version; workload justification; input sizes \\
			Metrics & Execution time; IPC/CPI; energy per task; EDP; performance/W;
			code size; cache misses; memory traffic \\
			Statistics & Number of runs; mean/median; dispersion; significance
			tests \\
			Artefacts & Configuration files; scripts; analysis code; repository
			DOI \\
			\bottomrule
		\end{tabularx}
	\end{table}
	
	\subsubsection{Component 3: Multi-Criteria Decision Model --- Formal
		Specification}
	\label{sec:decision-model}
	
	A described decision model at only narrative level (e.g.\ ``normalise and
	weight'', ``score and rank'') is not reproducible: different analysts
	given the same description would not necessarily get the same procedure.
	This subsection provides a complete formal specification, explicitly
	using known mechanics from the MCDA (Section~\ref{sec:mcda-gap}), instead
	of developing new mechanics.
	
	\textbf{Step 1: Establish the context of the decision.} The
	decision-maker sets the target workload domain, deployment environment,
	binding constraints (e.g., power or area limits) and decision time
	horizon. This step only performs a procedure with no output number.
	
	\textbf{Step 2: Choose evaluation dimensions and metrics.} The default
	set of dimensions are \CIAEP{}'s metric set (Section~\ref{sec:ciaep}):
	performance, energy, security overhead, code density, ecosystem maturity
	and TCO. These dimensions may be expanded or contracted as necessary
	depending on the type of increment, for example, by the decision-maker,
	with justification.
	
	Suppose that there are $m$ candidate architectures $A_1, \ldots, A_m$ and
	$n$ evaluation dimensions $C_1, \ldots, C_n$, both measured by the
	\CIAEP{}, giving a raw performance matrix $\mathbf{X} = [x_{ij}]$ with
	$x_{ij}$ denoting the result of measuring the performance of architecture
	$A_i$ on the dimension $C_j$.
	
	\textbf{Step 3: Normalise.} In order to reach the default procedure, as
	much as the standard MCDA \textsuperscript{27} asks, \CIAEP{} considers
	min-max normalisation as a default procedure, as dimensions are measured
	from incommensurable dimensions (seconds, joules, bytes, currency, etc.).
	If the criterion is higher valued, the better, then for a benefit
	criterion the condition is:
	\begin{equation}
		r_{ij} = \frac{x_{ij} - \min_i(x_{ij})}{\max_i(x_{ij}) - \min_i(x_{ij})}
		\label{eq:benefit}
	\end{equation}
	and for a cost criterion (lower is better):
	\begin{equation}
		r_{ij} = \frac{\max_i(x_{ij}) - x_{ij}}{\max_i(x_{ij}) - \min_i(x_{ij})}
		\label{eq:cost}
	\end{equation}
	
	In such a way that all normalised values $r_{ij}$ are contained in the
	$[0,1]$ interval, and that $1$ is always the most favourable observed
	value along this dimension. If the decision-maker desires to include
	information on the range of observed values from a larger reference set
	of architectures, then z-score normalisation is indicated as an
	acceptable alternative --- whichever is used must be reported and remain
	consistent across all alternatives analyzed for a given decision.
	
	\textbf{Step 4: Elicit weights.} Two alternative weighting-elicitation
	procedures were specified, both adapted to existing MCDA practice instead
	of newly invented: (a) pairwise comparison, a procedure developed by
	Saaty \textsuperscript{26} in which stakeholders fill an $n \times n$
	pairwise comparison matrix on Saaty's 1--9 scale, the weights are
	calculated from the principal eigenvector of the matrix, and a
	consistency ratio (CR) is computed and reported; and (b) direct swing
	weighting, in which stakeholders rank the dimensions according to the
	importance of moving each dimension from its lowest to its highest
	observed value while keeping other dimensions constant, and assign points
	(summing to 100) reflecting the relative importance of these swings. The
	procedure for elicitation, the identity and number of stakeholders that
	have been consulted, and the resulting weight vector
	$\mathbf{w} = (w_1, \ldots, w_n)$ with the weights summing to 1, should
	be reported in full --- this was the specification that was not stated in
	the previous presentation of this model, when analysts were only asked to
	``seek input from stakeholders using a systematic approach''.
	
	\textbf{Step 5: Score and rank.} The default scoring function adopted by
	\CIAEP{} is the weighted-sum model which is widely used and is
	interpretable \textsuperscript{28}:
	\begin{equation}
		S_i = \sum_{j=1}^{n} w_j \cdot r_{ij}
		\label{eq:weighted-sum}
	\end{equation}
	
	The scores $S_i$ are assigned to architectures. Architectures are ranked
	according to their score $S_i$. \CIAEP{} replaces the weighted-sum model
	with an outranking alternative, defined after ELECTRE's
	concordance/discordance logic \textsuperscript{29}, if a criterion is
	thought to be strongly non-compensatory, i.e.\ there is no relation
	between the severity of the security weakness and the strength of the
	other criteria.
	
	\textbf{Step 6: Sensitivity and uncertainty analysis.} At the minimum,
	one-at-a-time (OAT) sensitivity analysis, which involves changing one
	weight in the range of its elicited value (e.g., $\pm 50\%$ of the
	elicited value, renormalised to weights summing to 1) and recording the
	change in the change of ranking, is required, and in fact Monte Carlo
	sensitivity analysis is required where possible, involving sampling
	weights from a specified distribution (e.g., a Dirichlet distribution
	centred on the elicited weights) and estimating the probability of each
	architecture being ranked first by simulated draws, following general
	sensitivity-analysis approach formalised for deterministic MCDM methods
	by Triantaphyllou and Sanchez \textsuperscript{28}. A ranking that will
	vary significantly when the weights are perturbed slightly and plausibly
	is considered unstable, and it should not be presented with unwarranted
	confidence.
	
	\textbf{Step 7: Deal with missing or ambiguous data.} If a measurement is
	not available for a particular architecture-dimension combination,
	\CIAEP{} requires the analyst to either exclude the dimension from the
	aggregate score for all architectures and report this as such, or to
	impute a value by using a procedure explicitly stated and justified by
	the analyst (e.g., the observed mean for the dimension across all other
	architectures), and to report the imputation explicitly as a sensitivity
	case alongside the primary, non-imputed result.
	
	\textbf{Step 8: Make with reservations.} The final recommendation should
	include the conditions that apply to the recommendation, the degree to
	which the evidence will support the measurement for each dimension
	(Section~\ref{sec:evidence-quality}), the result of the sensitivity
	analysis (Step 6), and the important uncertainties (Step 6). It
	explicitly declares this output to be a recommendation, rather than a
	determination: the ultimate decision on what architecture will be
	selected remains with the decision-maker, who will consider factors which
	are not encompassed in the framework.
	
	\begin{figure}[htbp]
		\centering
		\includegraphics[width=\textwidth]{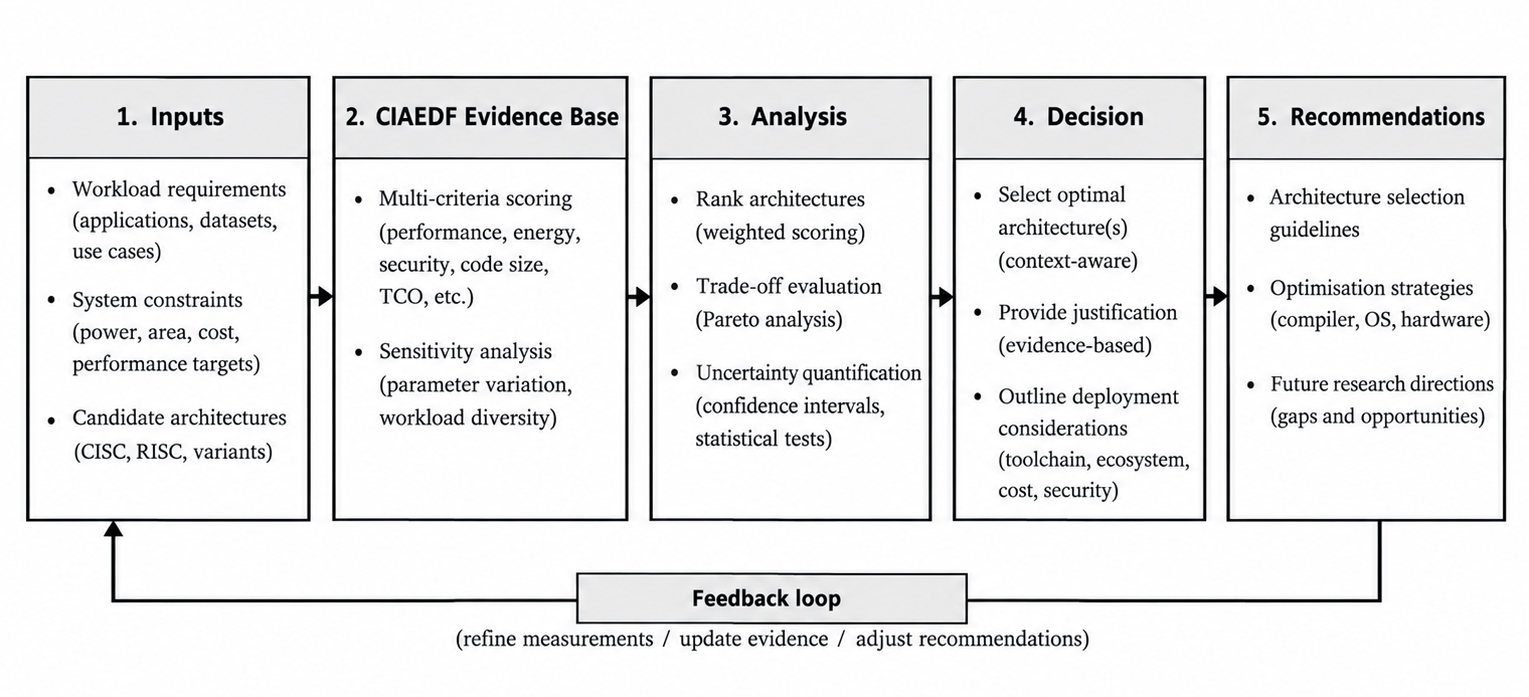}
		\caption{The \CIAEDF{} decision workflow, from inputs through evidence
			base, analysis and decision to recommendations, with an explicit feedback
			loop.}
		\label{fig:workflow}
	\end{figure}
	
	\subsubsection{Relationship to Existing MCDA Frameworks and Benchmarking
		Proposals}
	\label{sec:mcda-relationship}
	
	The choice model developed by \CIAEDF{} (Section~\ref{sec:decision-model})
	is not something that is invented, but is clearly based on and follows
	some of the mechanics of MCDA. It adopts the standard weighted-sum model
	for scoring, the standard min-max normalisation as used in TOPSIS
	\textsuperscript{27}, the pairwise comparison method
	\textsuperscript{26} and the standard swing weighting as the weighting
	procedures, the concordance/discordance logic of ELECTRE
	\textsuperscript{29} as the outranking alternative, and the general
	approach of Triantaphyllou and Sanchez \textsuperscript{28} for
	deterministic MCDM methods as the sensitivity-analysis procedure. The
	contribution of the \CIAEDF{} to these methods are not new
	decision-aggregation mechanisms, but (i) the domain-specific \CIAEP{}
	measurement protocol which is used to gather input scores for the
	cross-ISA decision matrix, which not a single general MCDA method
	specifies, and (ii) the explicit, mandatory linking of the measurement
	stage to the decision stage, so that evaluating the evidence quality of a
	dimension (Section~\ref{sec:evidence-quality}) results in an explicit
	flag in the final recommendation (Step 8) rather than in it being treated
	as equally reliable as a High-quality dimension. While the existing
	cross-ISA benchmarking tools, like CARM (by Morgado et al
	\textsuperscript{25}), only consider the measure, \CIAEDF{} introduces an
	aggregation layer. \CIAEDF{} is, therefore, not a new decision-analytic
	technique per se, rather an integration and adaptation of the existing,
	well-developed, and accepted components.
	
	\subsubsection{A Worked Hypothetical Illustration}
	\label{sec:worked-example}
	
	In order to show that the specification in subsection
	\ref{sec:decision-model} is operable, a complete example is given in this
	subsection to demonstrate that it is possible to follow the
	specification step-by-step to result in a determinate recommendation. All
	the numbers below are possible and representative but not actual results
	of measurements. This worked example illustrates the mechanics of the
	decision procedure, but doesn't, nor could it, demonstrate that the
	results of the procedure are valid, reliable or better than expert
	judgement, as there is no empirical data to support it. The explicit
	goal of the Stage-1-to-4 validation roadmap of
	Section~\ref{sec:validation} (which, like the previous version, remains
	unexecuted) is that demonstration.
	
	\textbf{Illustrative scenario.} An illustrative systems team will choose
	one of three possible architectures to implement an edge-AI inference
	deployment in the light of an illustrative five-year TCO window and an
	illustrative power ceiling: (A) general-purpose x86-64 server part, (B)
	ARM server part, and (C) a RISC-V development-class server part with a
	custom vector-acceleration extension. For the purpose of simulation, it
	is assumed that the measurements are of hypothetical \CIAEP{} type as
	indicated in Table~\ref{tab:worked}.
	
	\begin{table}[htbp]
		\centering
		\caption{Worked hypothetical example (ILLUSTRATIVE / HYPOTHETICAL
			VALUES ONLY --- not empirical measurements).}
		\label{tab:worked}
		\scriptsize
		\begin{tabularx}{\textwidth}{@{}>{\raggedright\arraybackslash}p{2.6cm}
				>{\centering\arraybackslash}p{0.8cm}
				>{\centering\arraybackslash}p{1.1cm}>{\centering\arraybackslash}p{1.0cm}
				>{\centering\arraybackslash}p{1.6cm}
				>{\centering\arraybackslash}p{0.9cm}>{\centering\arraybackslash}p{0.9cm}
				>{\centering\arraybackslash}p{0.9cm}@{}}
			\toprule
			\textbf{Dimension (direction)} & \textbf{Weight} &
			\textbf{A: x86-64 raw} & \textbf{B: ARM raw} &
			\textbf{C: RISC-V vector raw} & \textbf{A norm.} & \textbf{B norm.} &
			\textbf{C norm.} \\
			\midrule
			Performance, inferences/s (benefit) & 0.30 & 850 & 780 & 900 & 0.583
			& 0.000 & 1.000 \\
			Energy, J/inference (cost) & 0.25 & 4.2 & 3.1 & 2.6 & 0.000 & 0.688 &
			1.000 \\
			Security overhead, 0--10 (cost) & 0.15 & 3 & 2 & 5 & 0.667 & 1.000 &
			0.000 \\
			Code size, KB (cost) & 0.10 & 980 & 1100 & 1050 & 1.000 & 0.000 &
			0.417 \\
			5-yr TCO, normalised units (cost) & 0.20 & 100 & 70 & 85 & 0.000 & 1.000
			& 0.500 \\
			Weighted-sum score $S_i$ & --- & --- & --- & --- & 0.375 & 0.522 &
			0.692 \\
			\bottomrule
		\end{tabularx}
	\end{table}
	
	With Step 3's min-max normalisation and illustrative Step 4 swing weights
	(performance 0.30, energy 0.25, security overhead 0.15, code density 0.10
	and TCO 0.20), and Step 5's weighted-sum model,
	$\mathrm{C}~(0.692) > \mathrm{B}~(0.522) > \mathrm{A}~(0.375)$ is the
	ranking of the three hypothetical architectures, in this case, the
	illustrative security-overhead score is lower for the RISC-V candidate,
	but the performance, energy and TCO are stronger.
	
\begin{figure}[htbp]
		\centering
		\includegraphics[width=\textwidth,height=0.90\textheight,keepaspectratio]{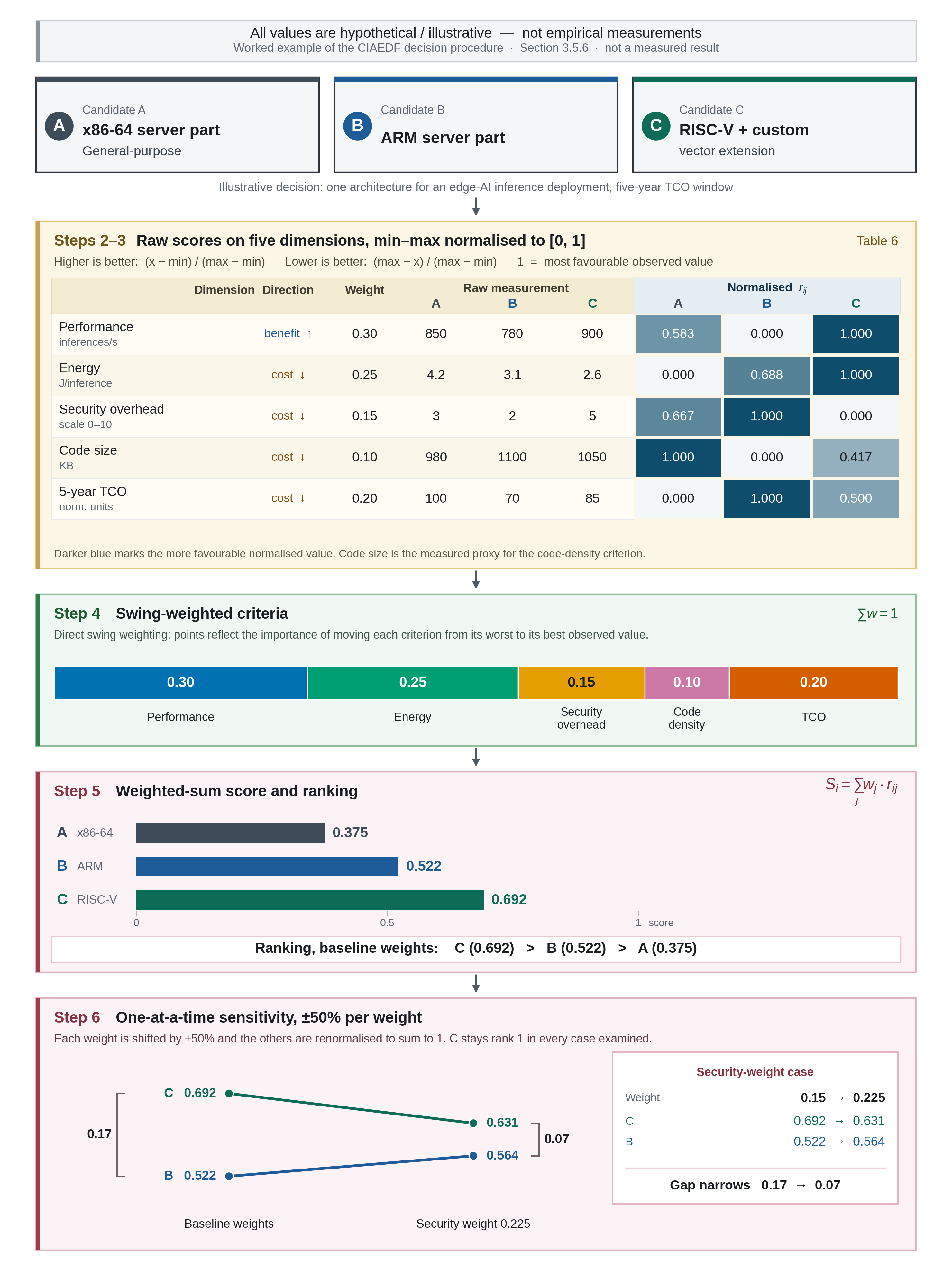}
		\caption{Schematic summary of the worked hypothetical illustration in
			Section~\ref{sec:worked-example}. All values shown are hypothetical and
			illustrative.}
		\label{fig:worked}
	\end{figure}

	In this illustrative case, this ranking is stable when each weight is
	varied by $\pm 50\%$ at a time, while the rest of the weights are
	renormalised (Step 6's one-at-a-time sensitivity analysis: C is still
	top-ranked in all the cases studied). The margin is not even, however. At
	the maximum security overhead weight $(0.15 - 0.225)$, with the other
	weights adjusted accordingly, C's score drops to 0.631 and B's increases
	to 0.564 (the difference between the top two candidates is now about
	0.07, as opposed to about 0.17). In a real application, this narrowing
	would be explicitly reported as a decrease in the robustness of the
	decisions made under this weighting assumption, and would lead to
	improved quality of the security-overhead data, or a more structured
	stakeholder dialogue about the importance the decisions give to the
	security-overhead data, which would be the kind of output \CIAEDF{} is
	designed to surface a more structured stakeholder dialogue about the
	importance the decisions give to the security-overhead data --- that
	neither a bare weighted-sum calculation, reported without sensitivity
	analysis, would routinely make visible, nor an unstructured expert
	judgement would. This worked illustration is summarised schematically in
	Figure~\ref{fig:worked}.
	
	Perhaps we should stress again, in order to avoid confusion: this worked
	example demonstrates that the \CIAEDF{} decision procedure is not valid,
	but it is well-defined and computable. An empirical question concerns
	whether or not the recommendations in \CIAEDF{} lead to more real-world
	outcomes than do current practices and cannot be answered until and unless
	the authors perform that empirical work, which must be done via the
	roadmap developed in Section~\ref{sec:validation}.
	
	%---- Validation roadmap ----
	\subsection{Validation Roadmap}
	\label{sec:validation}
	
	The validation process of \CIAEDF{} is done in four steps each of which
	has its own operational, pre-specified success criterion, and not a
	narrative wish.
	
	\textbf{Stage 1: Simulation-based validation.} Run \CIAEP{} using matched
	microarchitectural configurations on x86, ARM and RISC-V; run SPEC CPU
	2017 and domain specific workloads; estimate power using McPAT. Success
	criteria: (a) results reproducible within a pre-registered tolerance over
	three independent runs; (b) the OAT sensitivity analysis outlined in
	Section~\ref{sec:decision-model}, Step 6, is completed and reported;
	(c) the relative contribution of the different ISA and microarchitectural
	parameters to the variance in the total score is quantified, rather than
	asserted narratively, via a variance-decomposition analysis (e.g., Sobol
	indices or an ANOVA-based decomposition).
	
	\textbf{Stage 2: FPGA prototyping.} Design and validate representative
	RISC-V and ARM cores on FPGA boards using identical memory hierarchy and
	I/O; compare to results obtained in Stage 1 simulation. Success
	criterion: Within a pre-specified tolerance, simulation to FPGA
	discrepancy of less than $\pm 15\%$ for performance and less than
	$\pm 20\%$ for energy, the tolerance and its justification are
	pre-registered before data collection.
	
	There is another stage where the control of hardware deployment is
	established: \textbf{Stage 3: Controlled hardware deployment.} Install
	identical platforms (x86 server, ARM server and RISC-V development board)
	and software stacks, if possible, using full \CIAEP{} reporting. Success
	criterion: All of the evidence fields required for \CIAEP{} are complete
	and the recommendations for the decision model
	(Section~\ref{sec:decision-model}) are invariant to the sensitivity
	analysis (Step 6) for plausible weight ranges.
	
	\textbf{Stage 4: Case studies.} Use the decision model to real
	architecture-selection scenarios and compare its recommendations to
	deployment results or independently obtained expert-judgement baseline
	architecture-selection scenarios. Success condition: recommendations are
	actionable, transparent and in line with the stated priorities of
	stakeholders; limitations and failure conditions are well documented
	including an example of a failure condition where the framework's
	recommendation was not the outcome that was ultimately judged as correct.
	
	It is explicitly falsifiable: If after empirical validation of its value,
	it turns out that in all the studied dimensions the effects of ISA are
	negligible when the microarchitecture is taken into account, or that the
	recommendations formulated by the decision model remain unstable when
	varying the weights of the elements of the model within plausible ranges
	for most of the realistic cases, then the value of the framework must be
	lowered accordingly, and the authors promise to report a negative result
	if it occurs.
	
	%---- Implications ----
	\subsection{Implications}
	\label{sec:implications}
	
	\subsubsection{Theoretical Implications}
	\label{sec:theoretical-impl}
	
	In this review, a theoretically deflationary outlook on the difference
	between CISC and RISC is followed: the binary is still a meaningful
	description of design heritage and of encoding philosophy, but is by
	itself neither analytically sufficient to explain current performance,
	nor to describe the outcome of energy or security. This perspective is
	not unique to this review, but rather is directly based on the
	convergence literature that was described in
	Section~\ref{sec:convergence}, and what's important is that it has
	implications for architectural taxonomy that are worth restating: A
	taxonomy of the kind described in Section~\ref{sec:isa-micro}, a
	post-ISA taxonomy, is more analytically useful than a single binary label
	for characterizing architectures by design philosophy, microarchitectural
	strategy, ecosystem position, and extensibility model.
	
	\subsubsection{Methodological Implications}
	\label{sec:methodological-impl}
	
	Confounds and uncertainty should be documented explicitly and
	reproducibility artefacts should be shared as routine rather than
	exception when cross-ISA comparisons are made. Journals and conferences
	that evaluate architecture comparison studies could use a reporting
	checklist similar to that of \CIAEP{}'s minimum reporting checklist
	(Table~\ref{tab:checklist}); reviewers of architecture comparison studies
	would need to make a clear judgment on whether the conclusions of a study
	are due to ISA effects or whether they are more closely related to the
	implementation variables that might be correlated with ISA for the sample
	being studied.
	
	\subsubsection{Industrial and Practical Implications}
	\label{sec:industrial-impl}
	
	ISA-level design should be considered in conjunction with its
	microarchitectural and system-level implications and impacts, not alone,
	particularly when considering code density and security-primitive design
	in addition to raw performance, in making processor design decisions.
	
	Compiler developers need to realize that the current performance
	comparisons of cross-ISAs are very dependent on the quality of the
	compiler, and that any such comparison should include the version and
	optimisation options used by the compiler.
	
	When considering architecture options, energy efficiency, software stack
	maturity and workload diversity should be taken into consideration while
	considering total cost of ownership, while migration cost and ecosystem
	readiness should be considered independently according to the different
	workloads, and not only based on the comparisons given by the cloud
	infrastructure provider.
	
	While ISA philosophy is one factor, energy efficiency, customisation
	support (Sections~\ref{sec:riscv-ecosystem} and
	\ref{sec:heterogeneous}), and toolchain maturity
	(Section~\ref{sec:ecosystem}) are other significant considerations that
	are more relevant to embedded-system and edge-AI engineers choosing
	between ARM and RISC-V.
	
	Academic researchers are invited to focus on reproducible cross-ISA
	evaluation, integrated security-performance-energy analysis and
	decision-support methods appropriate to deep uncertainty, as identified in
	Section~\ref{sec:gap}.
	
	\subsubsection{Economic and Policy Implications}
	\label{sec:economic-impl}
	
	The economic significance of RISC-V is in part due to the avoidance of
	licensing fees, and in part due to other factors, such as considerations
	of resilience and architectural sovereignty in the supply chain which are
	outside the scope of this review but will be taken into account in the TCO
	dimension of \CIAEDF{}'s decision model. The TCO dimension is meant for
	use beyond the initial price tag of the product for architecture-selection
	decisions. The authors do not have independent policy expertise beyond
	this technical observation, but it seems sensible to propose public
	funding for open benchmarking infrastructure, as well as for reproducible
	cross-ISA research methods, as a policy implication of the findings in
	this review, in light of the evidence that Gap candidate 3
	(Section~\ref{sec:candidate-gaps}) is relevant.
	
	%---- Threats to validity ----
	\subsection{Threats to Validity and Limitations}
	\label{sec:validity}
	
	\subsubsection{Construct Validity}
	\label{sec:construct-validity}
	
	The three-level taxonomy in Section~\ref{sec:isa-micro} is designed to
	minimize (but not eliminate) construct-validity threats by separating
	ISA-level properties and from microarchitectural and system-level
	properties that are often, but incorrectly, referred to as ISA
	properties.
	
	\subsubsection{Internal Validity}
	\label{sec:internal-validity}
	
	The synthesis of the review is susceptible to confounding present in the
	underlying literature: the majority of primary studies are unable to
	fully control for each of the microarchitectural, compiler and
	process-technology factors simultaneously. The variation was not
	addressed with evidence-quality rubric, but rather was made explicit, and
	the evidence remains mixed. The remedy for future primary research is
	proposed as \CIAEDF{}, but has yet to be tested and the proposed remedy
	does not improve internal validity of the literature being synthesised in
	Sections~\ref{sec:synthesis}--\ref{sec:comparative} retroactively.
	
	\subsubsection{External Validity}
	\label{sec:external-validity}
	
	The conclusions drawn from the synthesized literature may not be
	universally generalizable to other implementations, workloads or time
	periods. Most controlled comparative studies use core implementations of
	the models which are less aggressive than commercial high performance
	implementations (Sections~\ref{sec:ilp}, \ref{sec:energy}); commercial
	implementations could behave differently. This is also noted in the
	underlying literature: workloads are far more well-represented for
	general-purpose and HPC workloads than edge-AI, domain-specific and
	heterogeneous-accelerator workloads, which have relevance to this review's
	focus (Section~\ref{sec:heterogeneous}).
	
	\subsubsection{Reliability and Reproducibility}
	\label{sec:reliability}
	
	This review's methodology is reported as thoroughly and transparently as
	the authors can make it (Section~\ref{sec:method}), but a few points about
	reliability and reproducibility impact directly and without qualification.
	This review is not a systematic review, but rather a critical/narrative
	synthesis, because the reasons outlined in Section~\ref{sec:protocol}.
	This manuscript will not meet the criteria for a certified and auditable
	systematic review and will not be expected to meet PRISMA criteria. No
	interrater reliability statistic was available
	(Section~\ref{sec:screening}) as the screening was done by a single
	reviewer who had borderline cases adjudicated by a group. Access to the
	database was limited to freely available and institutionally licensed
	sources, and search was limited to English language materials, which
	might have excluded relevant literature (especially not in English) on
	RISC-V and accelerator architecture. Due to the heterogeneity in the
	underlying studies' benchmark suites, measurement boundaries and
	generations of hardware, no formal meta-analysis was performed, so this
	narrative synthesis should not be interpreted as a pooled statistical
	estimate, but rather as an interpretive exercise and should be given due
	weight when interpreting the findings up to 29 October 2026, when the
	search took place, and as new work emerges.
	
	\subsubsection{Limitations of the Proposed Framework}
	\label{sec:framework-limitations}
	
	There is no empirical evidence of \CIAEDF{}. No formal specification is
	an empirical validation, and neither is the demonstration that the
	specified procedure is computable and that it yields a determinate,
	auditable output with a specific example as given in
	Section~\ref{sec:decision-model} and \ref{sec:worked-example},
	respectively. A formal specification is not an empirical validation, and
	neither is the demonstration that the specified procedure is computable
	and that it yields a determinate, auditable output with a specific
	example as given in Section~\ref{sec:decision-model} and
	\ref{sec:worked-example}, respectively. The effectiveness of \CIAEDF{}
	(decision quality improvement over that of current practice), its
	applicability in realistic organisational settings, and its predictiveness
	(recommendations correlating with real-world outcomes) are all empirical
	questions which remain open and will require to be answered by the use of
	the Stage 1--4 validation roadmap (Section~\ref{sec:validation}) --- none
	of these have been carried out as yet. Readers should regard
	
	\subsubsection{Evidence Quality and Source Limitations}
	\label{sec:evidence-limitations}
	
	The review is based on the peer-reviewed literature, architectural
	specifications and manuals, peer-reviewed surveys, and in one particular
	and identified case, a non-peer-reviewed repository deposit
	\textsuperscript{17}. As per the evidence-quality rubric
	(Section~\ref{sec:evidence-quality}) and the expanded energy-efficiency
	evidence base created in Section~\ref{sec:energy}, the non-peer-reviewed
	source is given little substantive weight in this review, and no
	substantive claim is made on the basis of the non-peer-reviewed source
	alone, but rather as an agenda-setting input that prompted further,
	successful search for peer-reviewed confirmation, including Suárez,
	Almeida and Blanco \textsuperscript{16}. Where mentioned, vendors are
	approached with a healthy dose of skepticism, and are cross-checked
	against independent peer-reviewed measurement as much as possible.
	
	%---- Future research ----
	\subsection{Future Research Directions}
	\label{sec:future}
	
	\begin{enumerate}[leftmargin=1.8em]
		\item \textbf{Complete the \CIAEDF{} validation roadmap.} The most
		pressing next step directly from this review is empirical: implement the
		\CIAEP{} protocol in gem5 on an ensemble of x86, ARM, and RISC-V
		configurations, and evaluate the effectiveness of \CIAEDF{}'s decisions
		over realistic uncertainty (Section~\ref{sec:validation}, Stage~1).
		\item \textbf{Standardised cross-ISA benchmark suites with confound
			documentation.} Create community governed suites for general-purpose,
		HPC, edge-AI and security workloads/flavours, report on confound
		mandatory.
		\item \textbf{Integrated security-performance-energy evaluation.} Include
		in \CIAEDF{} the wider variety of security mechanisms studied in
		Section~\ref{sec:security}, beyond just transient execution: capability
		architectures, pointer authentication, memory tagging, TEE.
		\item \textbf{Fidelity in simulation of aggressive microarchitectures.}
		Invest in gem5 configurations that are both realistic and believable for
		the commercial-scale out-of-order versions of the cores, and validate
		them directly against hardware, solving the external-validity limitation
		discussed in Section~\ref{sec:external-validity}.
		\item \textbf{Decision making in a regime of deep uncertainty.} Extend the
		sensitivity analysis element of \CIAEDF{} (Step~6 of
		Section~\ref{sec:decision-model}) to address situations where there is a
		true deep uncertainty in which plausible weight or evidence ranges cannot
		be meaningfully bounded.
		\item \textbf{ISA-compiler-microarchitecture co-design methodologies.}
		Establish systematic approaches to assessing co-designed systems,
		especially custom extensions to RISC-V
		(Section~\ref{sec:riscv-ecosystem}), in well-tuned baselines of other
		ISAs.
		\item \textbf{Longitudinal TCO studies.} Perform empirical analysis of
		total cost of ownership of architecture across multiple deployment
		scenarios in real scenarios, with multi-year time horizons.
		\item \textbf{Hardware and infrastructure for reproducibility that is open
			source.} Create common infrastructure as outlined by \CIAEP{}
		(Section~\ref{sec:ciaep}) for reproducible cross-ISA experimentation.
		\item \textbf{Expand literature representation beyond English language.}
		As recognized as a limitation, this review did not make a concerted
		effort to screen and pre-register non-English literature, which should be
		the focus of future systematic work on this topic, performed with the
		double-screening and pre-registration rigor applied in this review.
	\end{enumerate}
	
	%=====================================================================
	\section{Conclusion}
	\label{sec:conclusion}
	
	It was the intent of this review to determine if the CISC-RISC dichotomy
	is still analytically useful for understanding the performance, energy
	consumption and security characteristics of modern high-performance
	processor implementations and to determine the implications from that
	finding for a viable decision support proposal. The evidence presented in
	Sections~\ref{sec:foundations}--\ref{sec:gap} leads to three conclusions.
	
	1irst, the difference at microarchitecture level, which was a key point in
	the previous literature (Section~\ref{sec:convergence}), has been
	significantly blurred by the synthesis of this review. At
	microarchitecture level, the difference is already well recognised in the
	previous literature (Section~\ref{sec:convergence}) and is not something
	that this review has uncovered. The most important microarchitectural and
	implementation techniques shared by high-performance CISC and RISC
	implementations --- out-of-order processing, superscalar issue,
	speculative processing with $\mu$op translation --- account for most of
	the performance and energy differences observed, rather than the choice
	of ISA \textsuperscript{2,14}. The evidence base, which has been
	broadened through the collation of this review (Section~\ref{sec:energy}),
	including the empirical peer-reviewed work by Suarez, Almeida and Blanco
	\textsuperscript{16}, supports this conclusion better than a narrower
	evidence base, but also highlights the need to qualify energy-efficiency
	claims by implementation and not assert them in either direction without
	due care.
	
	Second, the distinction continues to have consequences in discrete,
	identifiable areas. There are real differences in key aspects of an ISA
	that are relevant to its capabilities, which are important for the
	specific class of workloads and deployment contexts, and have been
	demonstrated to differ between ISAs: Code density, instruction-encoding
	and decode complexity, software-ecosystem maturity, and, across a
	significantly wider swath of mechanisms than simply transient execution
	(Section~\ref{sec:security}), security vulnerability surface and security
	vulnerability mitigation cost.
	
	Third, a consequential evaluation gap exists, which is set apart from
	circularly (Section~\ref{sec:mcda-gap}). There is no standardised,
	reproducible, multidimensional methodology in the literature which
	separates the effects of ISA from confounds and at the same time also
	facilitates multi-criteria decision making under uncertainty. \CIAEDF{}
	is proposed as a solution to this lack: a conceptual, formally specified
	proposal (Section~\ref{sec:framework}); shown to be computable and
	auditable in a worked hypothetical case
	(Section~\ref{sec:worked-example}); with an explicit, falsifiable roadmap
	to empirical validation it has yet to be accorded
	(Section~\ref{sec:validation}). We don't claim to have made the empirical
	state of the art, in any sense proven to be advanced: The specification
	of an unvalidated proposal moves the state of the art in the art of
	specification, not the state of the art in the art of evidence, and the
	only thing that could advance the state of the art in the art of evidence
	is the execution of the validation roadmap.
	
	The thesis of this review is not that CISC is bad and RISC is good, it is
	that names are not enough, the choice of architecture must be based on a
	multidimensional, repeatable, and uncertainty-based assessment that takes
	into account workload, deployment environment and the economics of the
	architecture life cycle.
	
	%=====================================================================
	\section*{Declaration of Competing Interest}
	
	There are no competing financial interests or personal relationships that
	could have biased the authors in the writing of this paper.
	
	\section*{Funding}
	
	This research is not commercially related and did not use any specific
	funding source, public, private or not for profit.
	
	\section*{CRediT Authorship Contribution Statement}
	
	\textbf{Muhaisin Tiyumba Nantogmah:} Conceptualization, Methodology,
	Investigation, Writing --- original draft, Writing --- review \& editing,
	Project administration. \textbf{Salamudeen Alhassan:} Validation, Formal
	analysis, Data curation, Writing --- review \& editing. \textbf{Ibrahim
		Salifu:} Resources, Visualization, Writing --- review \& editing.
	
	\section*{Data Availability}
	
	The manuscript is a critical/narrative type of review; there is no
	original experimental data collected here, and only hypothetical values
	are used in the worked illustration in Section~\ref{sec:worked-example}.
	Reproducibility artefacts for the proposed \CIAEP{} protocol will be made
	available to a persistent repository, once Stage~1 of the validation
	roadmap (Section~\ref{sec:validation}) has been performed. Search strings,
	approximate screening-volume log described in
	Section~\ref{sec:screening}, evidence-extraction and
	evidence-quality-appraisal records described in
	Section~\ref{sec:evidence-quality} are available on reasonable request
	from the corresponding author.
	
	%=====================================================================
	%  References
	%=====================================================================

\end{document}